\documentclass{article}

\usepackage{arxiv}

\usepackage[utf8]{inputenc} 
\usepackage[T1]{fontenc}    
\usepackage{hyperref}       
\usepackage{url}            
\usepackage{booktabs}       
\usepackage{amsfonts}       
\usepackage{nicefrac}       
\usepackage{microtype}      
\usepackage{lipsum}
\usepackage{graphicx}
\usepackage{orcidlink}
\graphicspath{ {./images/} }
\usepackage{threeparttable}

\title{Assessing Intrinsic Cognitive Load in Immersive Environments using Eye Movement Dynamics: A Data-Driven Approach with a Novel Dataset}

\author{
  Tuga Yousif \orcidlink{0000-0001-5073-0106} \\
  Ankara Yıldırım Beyazıt University \\
  Ankara,Türkiye \\
  \texttt{tugakariem@gmail.com}
  \And
  Abdullah Bulbul \orcidlink{0000-0002-2527-2729} \\
  Ankara Yıldırım Beyazıt University \\
  Ankara,Türkiye \\
  \texttt{mabulbul@aybu.edu.tr}  
}

\begin{document}
\maketitle
\vspace{-62 pt}
\begin{figure*}[htb]
\centering
\includegraphics[width=14cm, height=7cm]{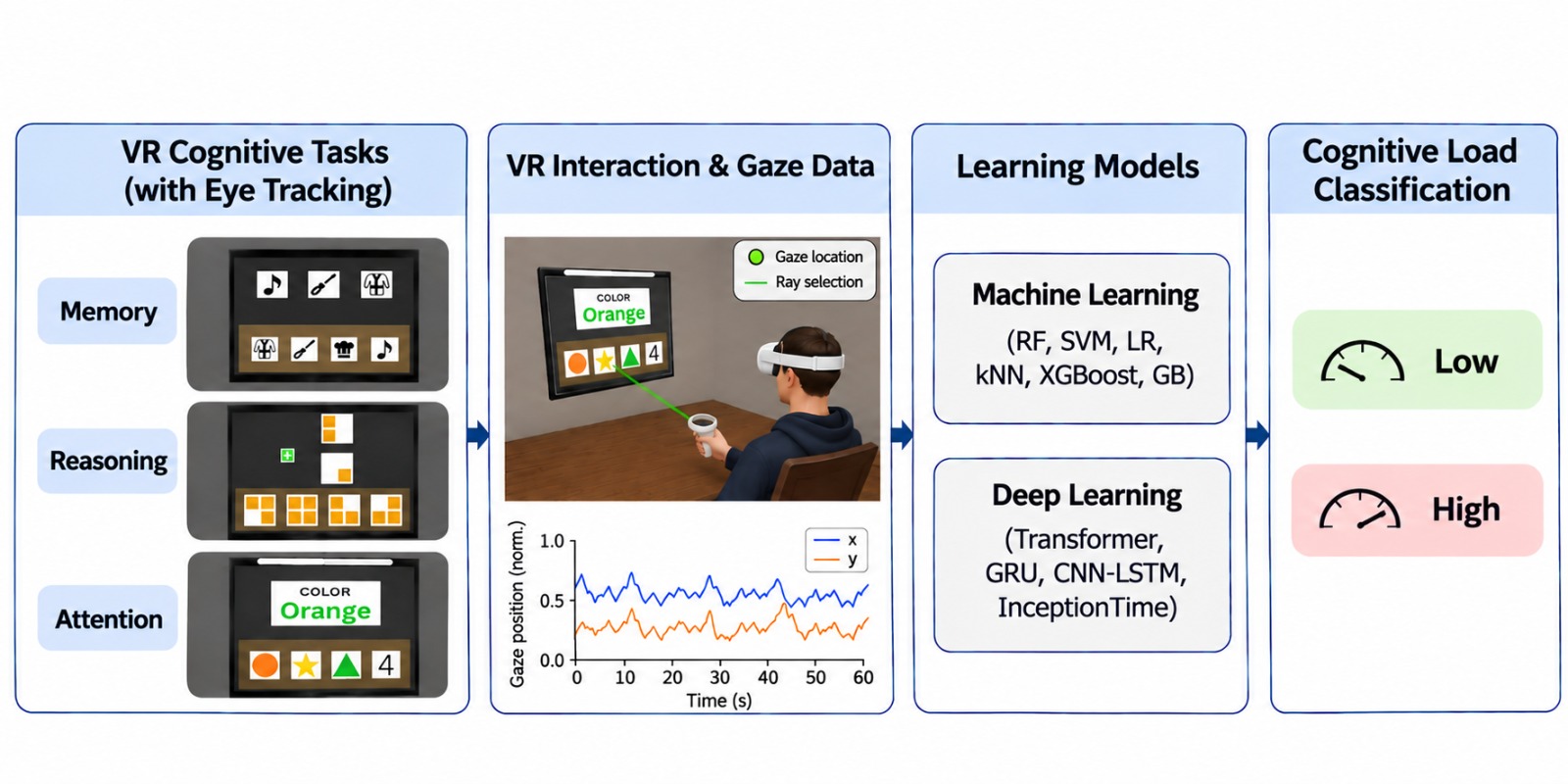}
\caption{Overview of the proposed VR-based intrinsic cognitive load assessment framework, illustrating three cognitive tasks (memory, reasoning, and attention), and the collection of eye-tracking and task-performance data. Machine learning models using extracted gaze-related features and deep learning models operating on raw gaze data were used to classify intrinsic cognitive load into low and high levels. The framework highlights the potential of eye tracking for continuous, non-intrusive cognitive load assessment in immersive environments.}
\label{vr}
\end{figure*}

\begin{abstract}
Accurately assessing intrinsic cognitive load in immersive virtual reality (VR) remains challenging. Many studies treat cognitive load as a single construct, limiting the isolation of mental demands arising from task difficulty. This study focuses on intrinsic cognitive load by systematically manipulating task difficulty while minimizing extraneous demands. The framework incorporates three progressively challenging VR tasks targeting attention, memory, and reasoning. This design enables assessment across different cognitive functions rather than relying on a single task. Eye-tracking and task-performance data were collected from 35 participants. Intrinsic Cognitive load was formulated as a binary classification problem, with task performance serving as an objective proxy. Machine-learning classifiers were evaluated using engineered eye-movement features, while deep-learning models learned temporal representations from raw gaze time series. The best-performing machine-learning configuration, a Random Forest classifier combining correlation-based filtering and ANOVA feature selection, achieved 82.29\% accuracy, 80.56\% macro-F1, and 0.860 ROC-AUC. The best-performing deep-learning model, a Transformer classifier, achieved 84.53\% accuracy, 82.34\% macro-F1, and 0.8773 ROC-AUC. These findings demonstrate the potential of eye tracking to estimate intrinsic cognitive load across diverse cognitive tasks and provide a foundation for adaptive VR systems. We also provides an open-source experimental framework and dataset to support reproducibility and future research. 
\end{abstract}


\section{Introduction}\label{sec1}
Virtual reality (VR) technology has rapidly gained popularity across various industries such as education, healthcare, and entertainment \cite{vr_general}. Through immersive headsets and interactive interfaces, VR creates simulated environments that enhance user engagement and learning outcomes. In educational contexts, VR provides experiential and interactive learning environments that support deeper understanding and improved knowledge retention \cite{vr_education}. 
Similarly, in professional training, VR simulations can replicate complex real-world scenarios, allowing individuals to practice tasks and acquire skills in a safe and controlled environment \cite{vr_general,vr_training_cl_in_vr3_dual_task2}. As VR technology continues to advance, it is increasingly important to understand how users process information within immersive environments, particularly in terms of cognitive load, which directly influences learning effectiveness and skill acquisition.

Cognitive load refers to the mental effort required to process information in working memory \cite{sweller1988cognitive}. According to Cognitive Load Theory (CLT), cognitive load comprises three distinct components: intrinsic, extraneous, and germane cognitive load. Intrinsic cognitive load arises from the inherent difficulty of the task. Extraneous cognitive load results from ineffective instructional design or environmental distractions that impose unnecessary demands on working memory. Germane cognitive load refers to the cognitive resources devoted to processing and organizing information to construct and strengthen knowledge structures \cite{sweller1988cognitive,cl_types}. Despite the benefits of VR, evidence suggests that immersive VR environments can impose higher cognitive load compared to traditional settings, which can lead to reduced learning outcomes, increased fatigue, and decreased task performance \cite{vr_training_cl_in_vr3_dual_task2,cl_in_vr,cl_in_vr2}. This highlights the importance of accurately assessing cognitive load in VR in order to optimize user experience and performance. In particular, there is a growing need for real-time cognitive load assessment in VR that enables the dynamic adjustment of tasks based on the user’s current mental state, thereby preventing both overload and underload \cite{cl_low_high}.  

Measuring cognitive load in VR can be approached through various methods. Physiological measures such as electrocardiogram (ECG) \cite{physi_vr_stroop}, electrodermal activity (EDA) \cite{physi_vr_stroop,physi_vr_all}, heart rate (HR), electroencephalography (EEG) \cite{physi_vr_all} and pupillometry \cite{physi_vr_stroop, physi_vr_all} provide objective, real-time feedback on how the body reacts to
mental demands and has shown promise for measuring cognitive load in interactive VR. However, these measures can be influenced by factors beyond cognitive load, including stress, fatigue, or physical exertion, making it difficult to isolate cognitive load as the sole cause of observed changes \cite{physio_limitation}. Additionally, such methods may require specialized equipment and controlled conditions, which can limit their practicality in real-world applications in immersive environments.

Subjective methods, on the other hand, provide valuable insights into users’ perceived difficulty and overall satisfaction with the VR experience \cite{sub_all_cl}. While they can be effective for assessing cognitive load in perceptually rich environments, they are often time-consuming and distracting \cite{subj_pros_cons_dual}. Moreover, approaches that rely solely on self-reported measures are insufficient for capturing dynamic changes in cognitive load during continuous tasks. While such measures may demonstrate initial validity, they are inherently limited by their susceptibility to bias, highlighting the need for objective measures to provide more reliable and unbiased assessments of cognitive load \cite{sub_all_cl}.
Performance-based measures provide an objective way to assess cognitive load by evaluating users’ task performance. A common approach is the dual-task paradigm, where participants perform a primary task while simultaneously completing a secondary task. Cognitive load is then inferred from degradation in secondary task performance \cite{subj_pros_cons_dual}. Detection Response Task (DRT) is frequently used, where response time and omission rates serve as indicators of cognitive load \cite{vr_training_cl_in_vr3_dual_task2,dual_task1}. Introducing secondary tasks, despite their objectivity, can increase participants’ awareness of the experimental setup, making the experience feel artificial and disrupting natural interaction particularly in tasks that involve continuous engagement or movement \cite{subj_pros_cons_dual}.  

Behavioral measures are also used to estimate cognitive load, particularly in interactive environments where users’ physical actions provide additional information. These include motion tracking data obtained from VR headsets and hand controllers, which have shown promise in predicting cognitive load\cite{motion}. Behavioral measures also include eye behavior, which has emerged as a widely used approach for assessing cognitive load in VR. Commonly used eye-tracking metrics include fixations, blinks, and saccades. Fixations are periods during which the eyes remain relatively stable, whereas saccades are rapid eye movements that shift the gaze between fixation locations \cite{review_eye_def}. These metrics have been shown to reflect variations in mental effort and attentional demand \cite{eye_vr_review}. However, behavioral measures are often task-dependent and can be influenced by individual differences, which may limit their generalizability across different users and application contexts.

Given these considerations, we conclude that existing approaches for measuring cognitive load in VR involve inherent trade-offs, with no single method proving universally optimal. In this study, eye-tracking is adopted as the primary measure of cognitive load, as it offers several key advantages compared to other approaches. In particular, eye-tracking provides objective, continuous, and non-intrusive measurements, supported by extensive evidence in the literature. Furthermore, its increasing integration into modern head-mounted displays (HMDs) makes it a practical and scalable solution for real-time cognitive load assessment in VR. To address its limitations as a behavioral measure, this study proposes an experimental design that incorporates multiple tasks targeting different cognitive functions and evaluates models' generalization across these different tasks and unseen participants.

Despite the growing adoption of VR across various domains, accurately assessing cognitive load in immersive environments remains a significant challenge. In many existing studies, cognitive load is treated as a unitary construct, with intrinsic, extraneous, and germane components aggregated into a single measure \cite{eye_tracking_memory_attention}. This approach limits the ability to pinpoint the true source of mental effort and to apply targeted interventions. This study addresses this limitation by focusing on intrinsic cognitive load through the systematic manipulation of task difficulty, while controlling factors influencing extraneous cognitive load in VR \cite{cl_factors}. Germane cognitive load, which reflects useful mental effort associated with learning and schema construction, is not explicitly controlled and is instead allowed to naturally emerge as part of task engagement.

Task selection and design are important in cognitive load assessment, as different cognitive functions impose distinct demands on users. Previous studies have investigated cognitive load through tasks targeting memory, reasoning, and attention. Memory-based tasks, such as sequence memory task \cite{physi_vr_all} and n-back task \cite{eye_tracking_memory_attention} are especially effective for cognitive load assessment due to their reliance on working memory processes, particularly the retention and recall of information. Reasoning-based tasks are also widely used in cognitive load assessment, as they involve cognitive demands, particularly when solving complex problems. Common examples include mathematical problems \cite{physi_vr_pupuil_pulse} and logical puzzles, such as Sudoku \cite{math_reason}.  Attention-based tasks, such as Stroop-like \cite{physi_vr_stroop} and object-tracking tasks \cite{physi_vr_pupuil_pulse}, assess cognitive load by examining the demands of selective and sustained attention, particularly in the presence of conflicting stimuli or distractors. Prior studies have shown that tasks targeting different cognitive processes can induce varying patterns of eye behavior \cite{review_eye_contra,eye_contra_math_vis}. This variation may explain the inconsistent findings reported in the literature regarding eye-tracking metrics and their relationship with cognitive load. For instance, while some studies report increased fixation duration with higher cognitive load, others have observed the opposite trend, suggesting that eye movement patterns are influenced not only by cognitive load intensity but also by the nature of the task \cite{review_eye_contra}. This highlights the importance of employing diverse tasks that engage different cognitive functions to capture variations in eye behavior across a range of cognitive demands and improve the generalizability of findings. Unlike previous studies that often rely on a single task type, this research employs a diverse set of puzzle-based tasks targeting three core cognitive functions: memory, reasoning, and attention. These tasks are designed with progressively increasing levels of difficulty to systematically manipulate intrinsic cognitive load.

Building on these foundations, this research leverages eye-tracking data to predict task success in VR, which serves as an objective proxy for intrinsic cognitive load. Participants engage in cognitively demanding tasks targeting different core cognitive functions, with task difficulty systematically increased across levels to elicit varying degrees of cognitive demand.

\textbf{The main contributions of this study are as follows:}
\begin{enumerate}
\item \textbf{Intrinsic cognitive load assessment:} The study targets intrinsic cognitive load by systematically manipulating task difficulty while controlling extraneous factors in VR, providing a more controlled assessment based on task performance.

\item \textbf{Diverse cognitive tasks:} The study incorporates three distinct VR tasks targeting memory, attention, and reasoning, enabling the investigation of how eye behavior varies across different cognitive functions.

\item \textbf{Eye-tracking-based assessment:} Eye-tracking is used as an objective, continuous, and practical approach to cognitive load assessment, employing both traditional machine learning (ML) models with engineered features and deep learning (DL) models that learn latent representations directly from sequential eye-tracking data.

\item \textbf{Open-source experimental framework and dataset:} This study also contributes an open-source VR framework, including a novel dataset of eye-tracking and task-performance data, the Unity implementation of the three VR tasks, and the complete analysis pipeline. The dataset and source code are publicly available on \href{https://huggingface.co/datasets/TugaYousif/VR_Cognitive_Load_EyeTracking_Dataset/tree/main}{\textcolor{blue}{\underline{Hugging Face}}}
and
\href{https://github.com/TugaAhmed/vr-cognitive-load-eye-tracking}{\textcolor{blue}{\underline{GitHub}}}, respectively. In the absence of publicly available end-to-end resources for this type of study, this framework addresses a critical gap and supports reproducibility and future research in cognitive load assessment in VR.
\end{enumerate}

\section{Related Work}\label{sec2}

Recent studies have explored the use of eye-tracking combined with ML and DL techniques for cognitive load assessment in immersive VR environments. For instance, Souchet et al. \cite{physi_vr_stroop} studied cognitive load classification in VR using multiple behavioral and physiological modalities, including eye-tracking, ECG, and EDA. They used feature selection techniques and evaluated several ML classifiers, with Gradient Boosting achieving the best performance, reporting an accuracy of 87.23\% and an F1 score of 87.13\%. Gao et al. \cite{related_work_motion} investigated cognitive load detection during VR locomotion using eye-tracking data and explainable ML. They applied SHAP to interpret model predictions and identify informative eye-tracking features, with LightGBM achieving the best performance (78.2\% accuracy and 78.8\% F1 score). Similarly, Li et al. \cite{related_work_elderly} explored eye-tracking-based cognitive load classification among older adults in VR, comparing several ML and DL models across binary and three-class classification tasks. Their results showed that TCN achieved the best overall performance, with accuracies of 80.62\% and 74.18\%, respectively, under 5-fold cross-validation. However, its performance decreased under leave-one-subject-out (LOSO) validation, reaching 64.96\% and 52.48\%, respectively. Moving beyond discrete classification, Wei et al. \cite{physi_vr_pupuil_pulse} investigated continuous cognitive load estimation in VR using multimodal data, including eye-tracking and photoplethysmography (PPG). They proposed a dual-branch attention-based DL model that estimates real-valued cognitive load and quantifies prediction uncertainty, achieving a mean absolute error (MAE) of 0.11. The model also achieved 78.82\% accuracy in an auxiliary task-difficulty classification task using multimodal data fusion.

Despite demonstrating the potential of eye-tracking-based approaches for cognitive load assessment in VR, several of these studies combine eye-tracking with additional physiological modalities, increasing equipment requirements and system complexity, which may limit their practicality in real-world VR applications. Furthermore, while some studies evaluated generalization to unseen participants, the generalizability of these approaches across different task types and VR contexts remains insufficiently explored. To address these limitations, the present study relies exclusively on eye-tracking data collected through the eye-tracking capabilities integrated into modern VR headsets, eliminating the need for additional physiological sensors. Furthermore, the experimental design incorporates multiple tasks targeting different cognitive functions to investigate the generalizability of the proposed models across task types. The models are also evaluated on unseen participants to assess their ability to generalize beyond the individuals represented in the training data.

Another challenge in cognitive load assessment is distinguishing between its different components, namely intrinsic, extraneous, and germane cognitive load. Andersen and Makransky \cite{sub_all_cl} addressed this issue by developing the Multidimensional Cognitive Load Scale for Virtual Environments (MCLSVE), which further divides extraneous load into three dimensions: instructions, interactions, and the virtual environment. Using Item Response Theory and Confirmatory Factor Analysis across three studies, they provided initial evidence supporting the scale's validity and reliability. Despite providing a means of distinguishing between cognitive load components, subjective scales offer limited insight into how cognitive load evolves during an activity. This highlights the need for objective approaches that enable continuous cognitive load estimation while identifying its underlying components. This remains a relatively underexplored research direction, particularly in immersive VR environments.

Ekin et al. \cite{eye_contra_math_vis} investigated the use of objective eye-tracking and physiological indicators to distinguish between intrinsic and extraneous cognitive load. They designed two tasks to independently manipulate each component: a mental calculation task with varying arithmetic complexity to induce different levels of intrinsic load, and a visual search task with varying distractor complexity to manipulate extraneous load. They then applied Linear Discriminant Analysis (LDA) to classify cognitive load type and difficulty level. The model achieved 98.6\% accuracy in distinguishing intrinsic from extraneous load and 65.38\% accuracy across four categories combining load type and difficulty level. Similarly, Jin et al. \cite{eye_tracking_memory_attention} investigated the classification of different cognitive load types using eye-tracking data. Their study focused on distinguishing working memory load, associated with intrinsic cognitive demands, from visual attention load, associated with extraneous demands. They collected eye-tracking data from participants performing n-back and visual search tasks with varying difficulty levels. Several ML models were evaluated using eye-movement and pupillometry features, with SVM achieving the best performance, reaching an accuracy of 62.3\% and an F1 score of 62\%.   

Although these studies demonstrate the potential of objective measurements for distinguishing between cognitive load components, they primarily rely on task categories as proxies for specific load types. However, different cognitive load components are not necessarily mutually exclusive and may coexist within the same task. A task designed to induce intrinsic cognitive load may also introduce extraneous cognitive demands through its interface design or the presence of distractions. Therefore, task categories alone may not be sufficient to ensure the isolation of a particular component. This highlights the importance of carefully designing experimental conditions to manipulate the cognitive load component of interest while minimizing other sources of cognitive demand. In a related study, Zu et al. \cite{related_work_type3} investigated whether eye movements could be used to distinguish between all three cognitive load components within a multimedia learning environment. Rather than relying on separate task categories, they manipulated intrinsic load through sentence complexity and extraneous load through the presentation of redundant on-screen text alongside audio narration. Germane load was operationalized based on participants' performance on a subsequent transfer test. Their findings revealed that different eye movement measures were sensitive to different cognitive load components.

Building on these considerations, the present study focuses on assessing intrinsic cognitive load in immersive VR by systematically varying task difficulty while minimizing other sources of cognitive demand. Furthermore, we investigate eye-movement patterns across tasks targeting different cognitive functions, namely memory, reasoning, and attention. This allows us to examine whether changes in eye-movement patterns are primarily associated with increasing intrinsic cognitive load or are also influenced by the cognitive function involved and the specific task being performed. To the best of our knowledge, no previous study has systematically investigated the relationship between eye-movement characteristics and intrinsic cognitive load across multiple cognitive functions in an immersive VR environment. By addressing this gap, this study aims to contribute to a better understanding of the potential of eye tracking for assessing intrinsic cognitive load in VR.

\section{Methods}\label{sec3}

\subsection{Cognitive Task Design}
In this study, participants engaged in three VR-based cognitive tasks targeting memory, reasoning, and attention. These tasks are inspired by NeuroNation: Brain Training application (\href{https://www.neuronation.com/}{\textcolor{blue}{\underline{https://www.neuronation.com/}}}). Implemented in Unity game engine and designed to progressively increase in difficulty. 

\subsubsection{Memory Task}
\begin{figure*}[htb]
\centering

\includegraphics[width=6cm, height=7cm]{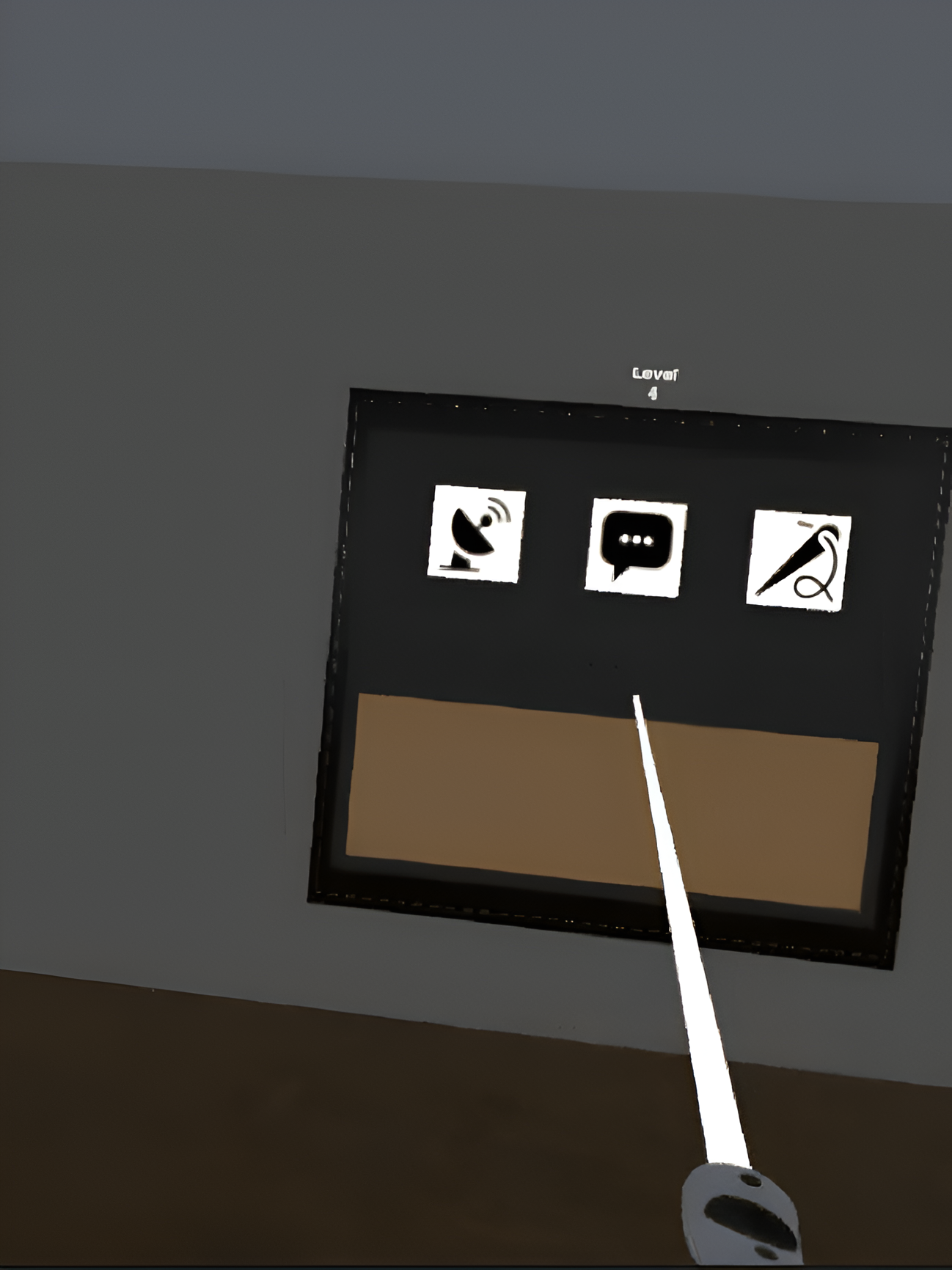}
\hspace{0.5cm} 
\includegraphics[width=6cm , height=7cm]{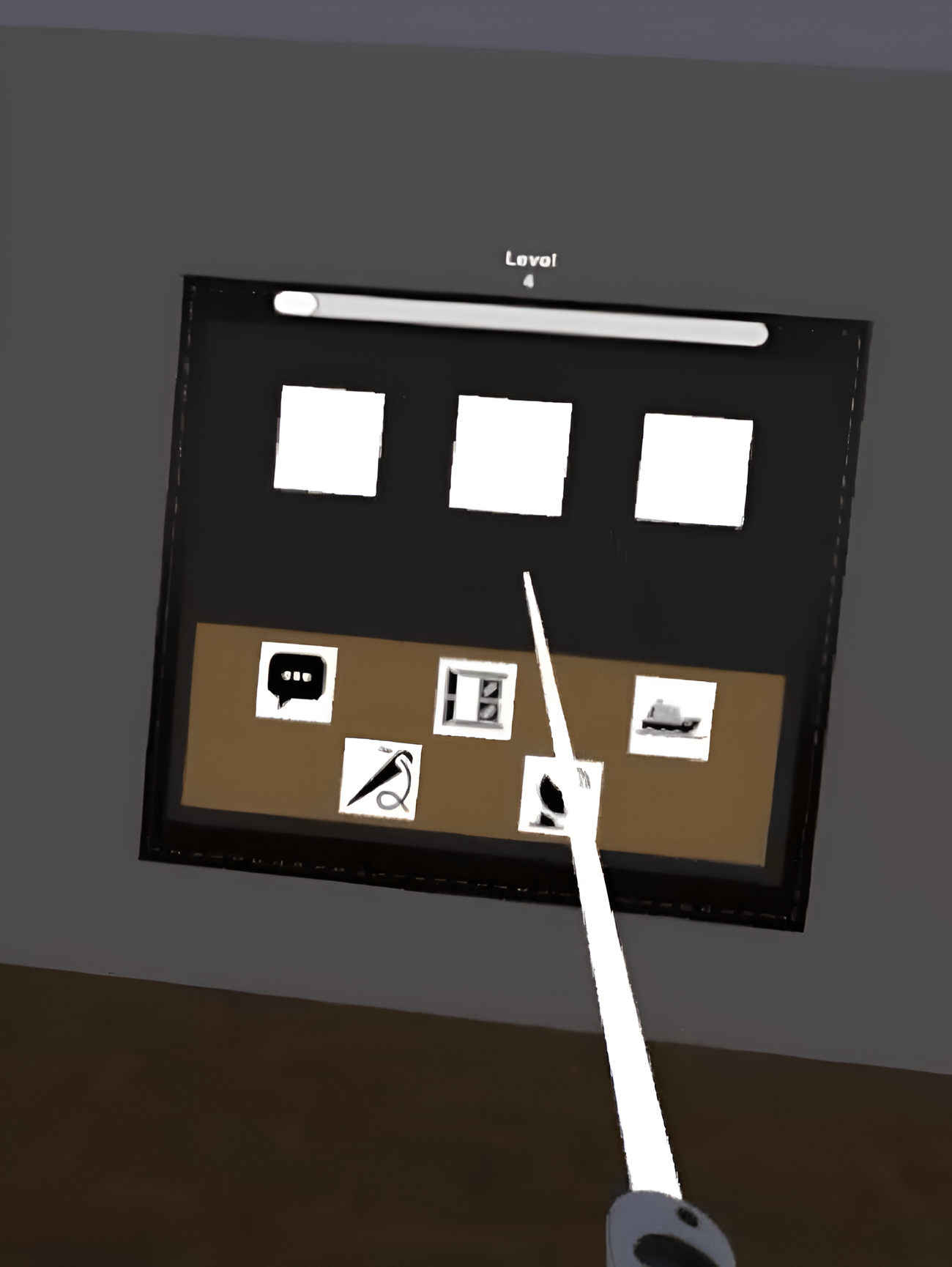}

\caption{Memory task interface at Level 4, showing the two task phases: (left) memorization of the objects and their spatial positions and (right) reconstruction of the original arrangement during the selection phase.}
\label{res1}
\end{figure*}

This task is inspired by the Restorer memory task from the NeuroNation application. Participants are presented with a set of objects that they must memorize and later recall. The task consists of two timed phases: an 8-second memorization phase, during which participants memorize the objects and their positions within a grid, followed by a selection phase. In the selection phase, some or all objects disappear, and participants must restore the original arrangement by selecting the correct objects from a set of options and placing them in the appropriate positions using a VR controller. Figure \ref{res1} illustrates the task interface at Level 4, showing both phases.

\begin{figure*}[htb]
\centering
\includegraphics[width=6.5cm, height=6.5cm]{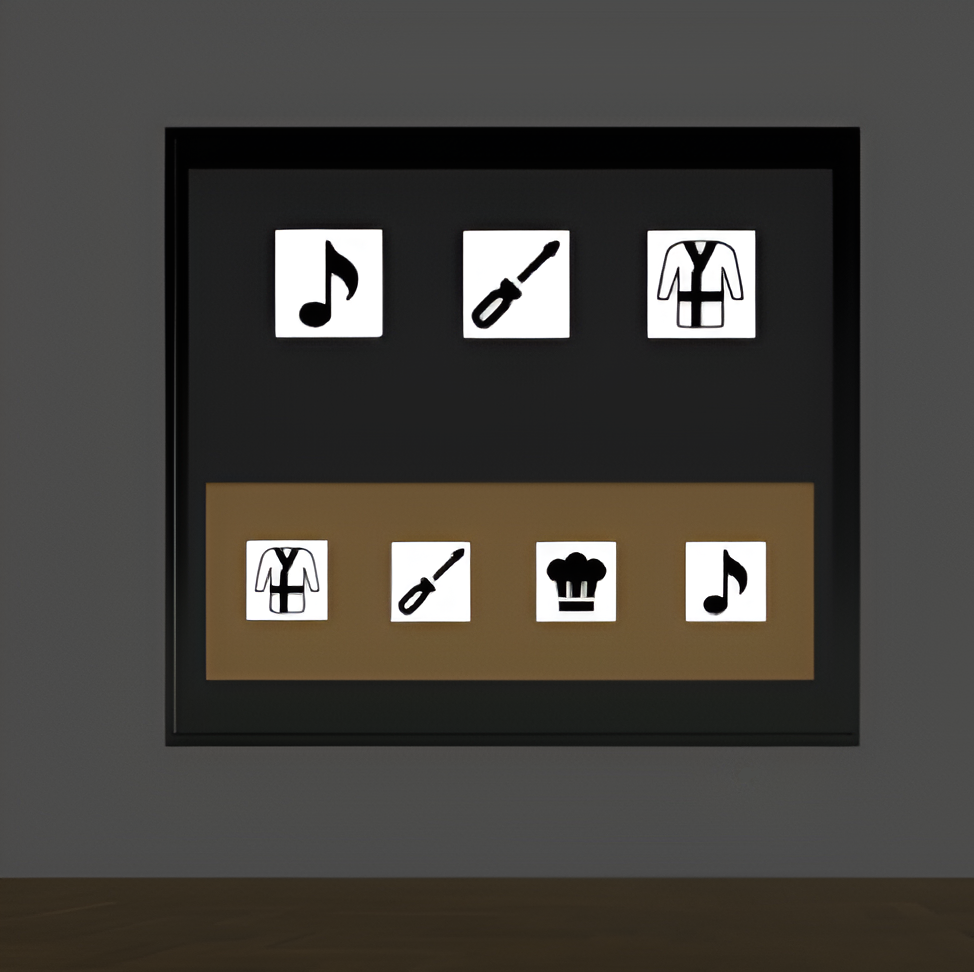}
\hspace{0.5cm} 
\includegraphics[width=6.5cm , height=6.5cm]{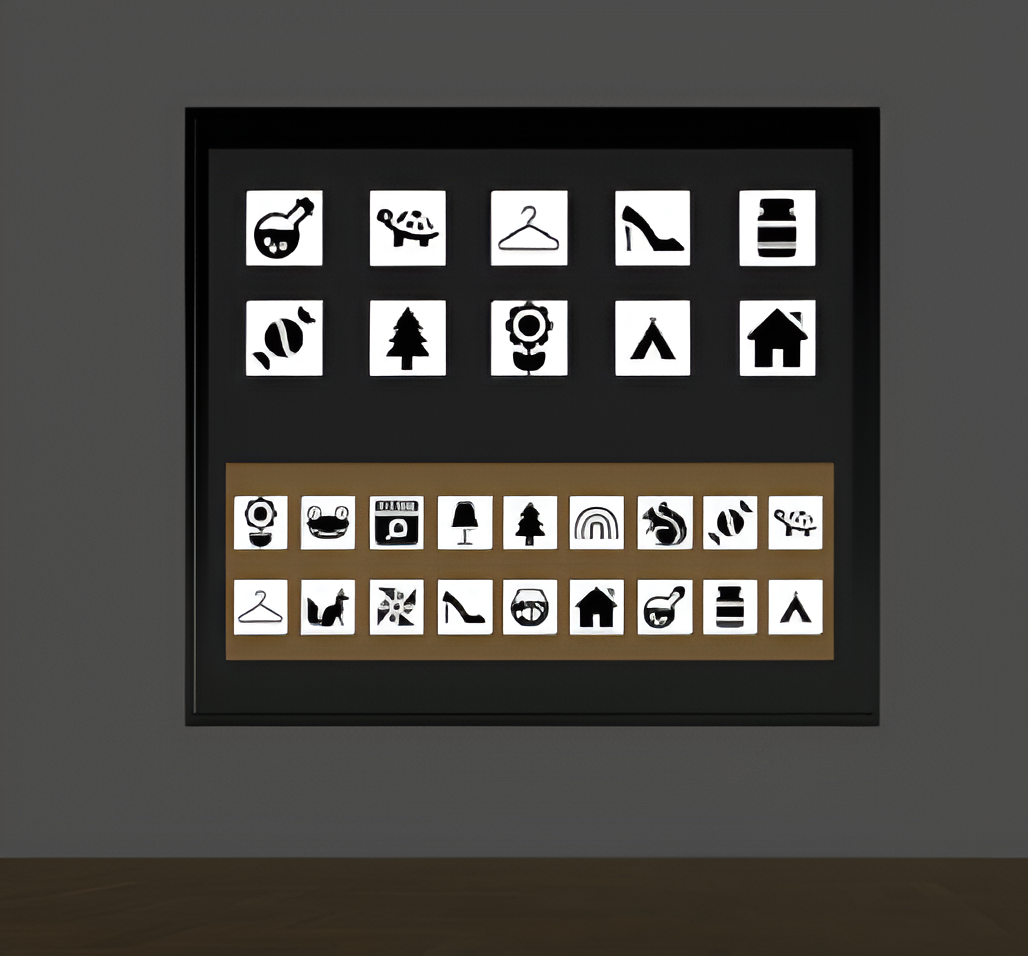}

\caption{Progression of difficulty in the memory task, illustrated by the interfaces at (left) Level 3 and (right) Level 26. The number of objects to memorize increases across levels, while the memorization period remains fixed at 8 seconds, increasing the demands on spatial memory and recall.}

\label{res2}
\end{figure*}

The task consists of 26 levels with progressively increasing difficulty. As levels advance, the number of objects increases while the memorization time remains fixed at 8 seconds, increasing the demand on spatial memory and recall. Additional difficulty arises from the random reconstruction order, where empty positions are not filled sequentially. The selection phase duration scales with task complexity, allocating 5 seconds per missing item. Figure \ref{res2} illustrates task difficulty progression, showing grid complexity at levels 3 and 26.

\subsubsection{Reasoning Task}
\begin{figure*}[htb]
\centering
\includegraphics[width=6.5cm, height=6.5cm]{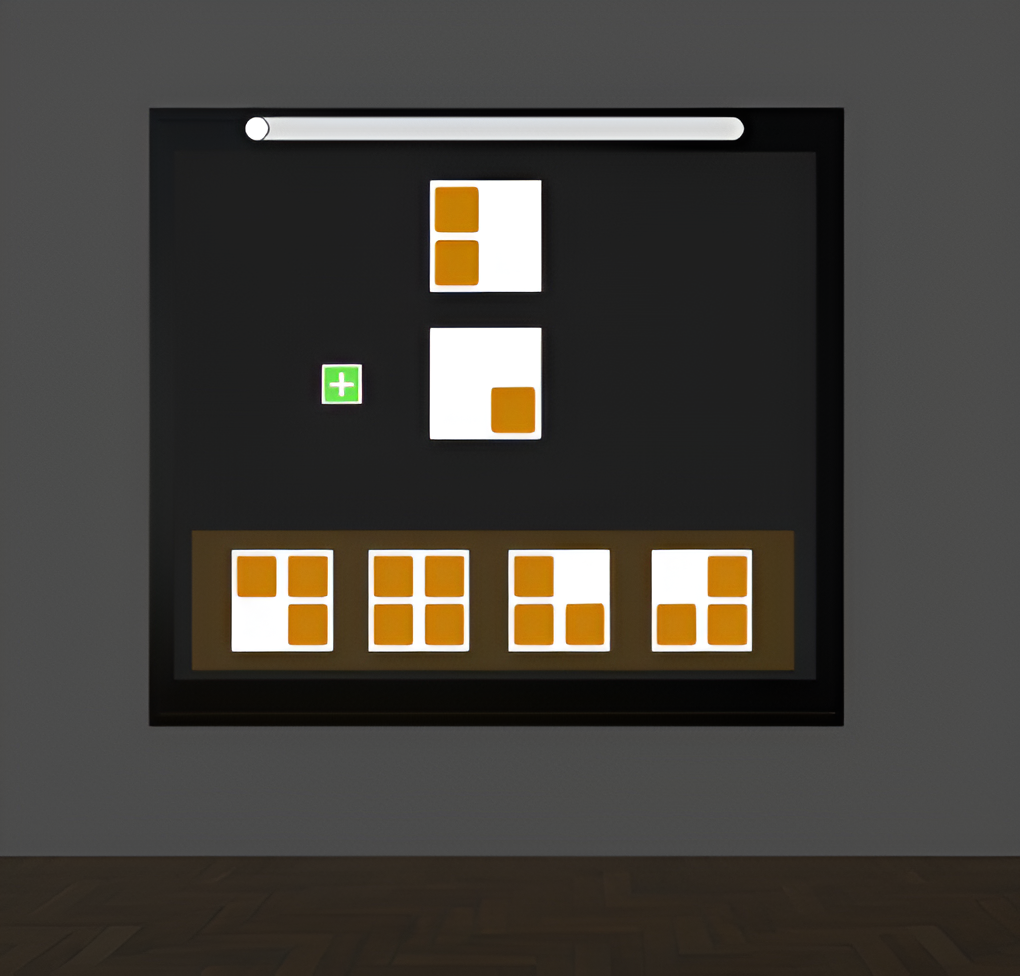}
\hspace{0.5cm} 
\includegraphics[width=6.5cm , height=6.5cm]{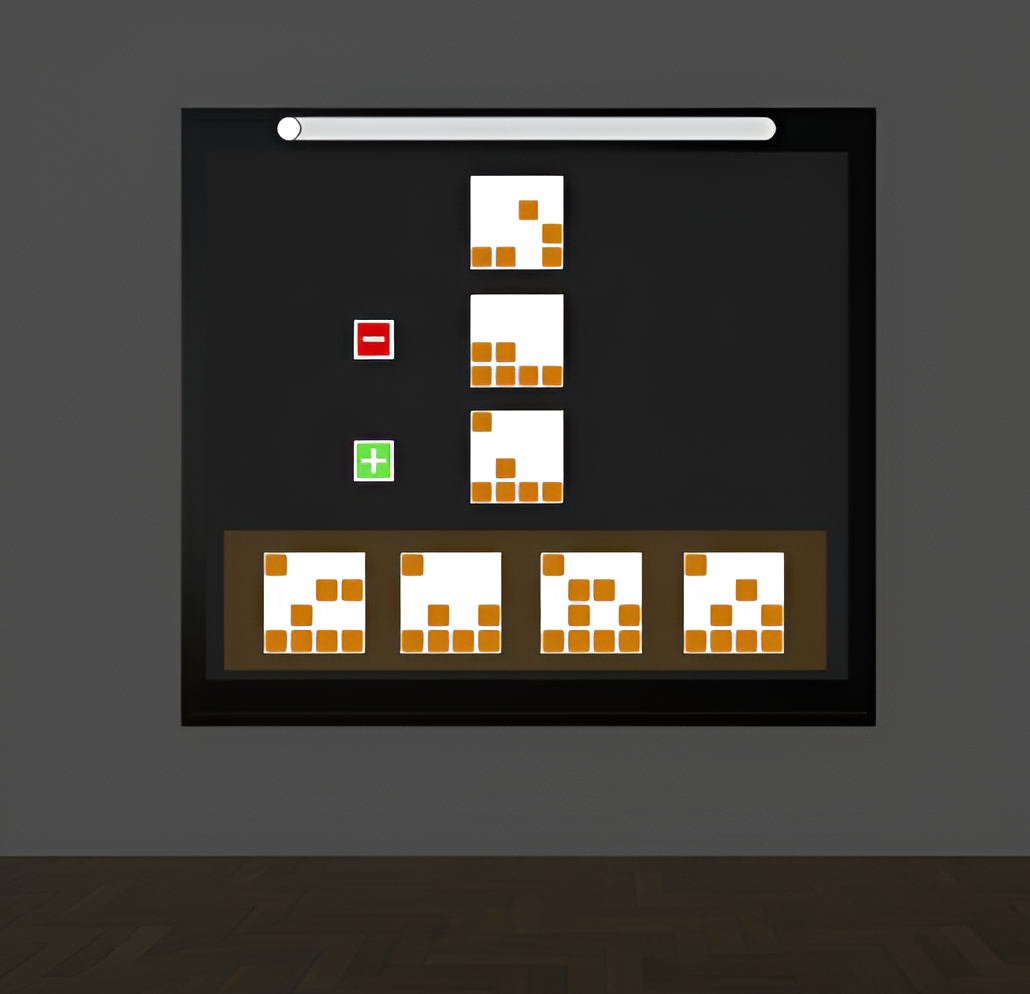}

\caption{Progression of difficulty in the reasoning task, illustrated by the interfaces at (left) Level 1 and (right) Level 22. The geometric shape combinations become increasingly complex through the introduction of additional shapes and the use of both addition and subtraction operations.}

\label{form}
\end{figure*}

This task, inspired by FormFusion from NeuroNation, involves selecting the correct shape that results from combining given shapes. Participants must mentally integrate geometric forms to determine which of the presented answer choices matches the composite image. The task increases in difficulty as the combinations become progressively more complex by introducing additional shapes and incorporating both addition and subtraction operations. The game consists of 26 levels, each with a 10-second time limit, encouraging rapid mental processing and decision-making. Figure \ref{form} shows the VR interface of the game at Levels 1 and 22.

\subsubsection{Attention Task}
\begin{figure*}[htb]
\centering
\includegraphics[width=6cm, height=6cm]{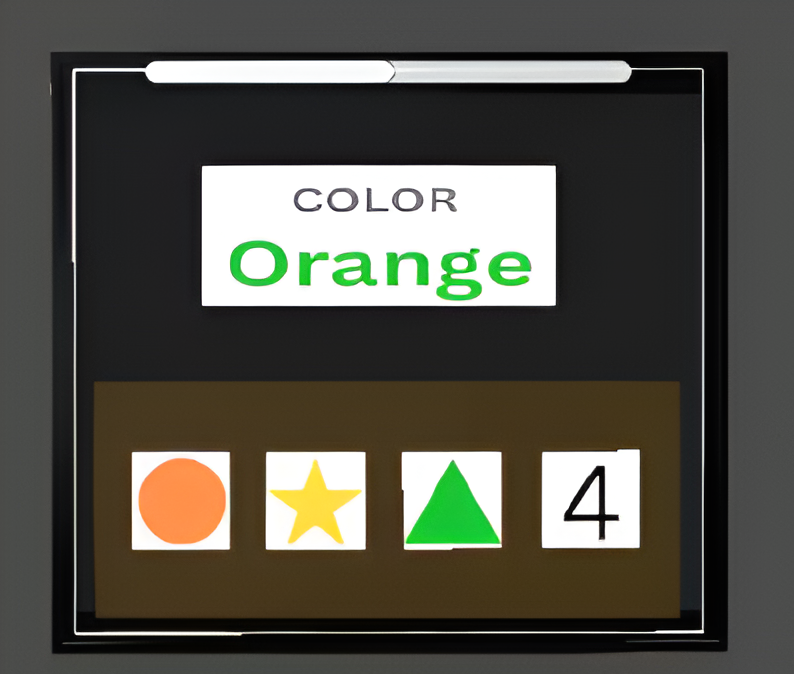}
\hspace{0.5cm} 
\includegraphics[width=6cm , height=6cm]{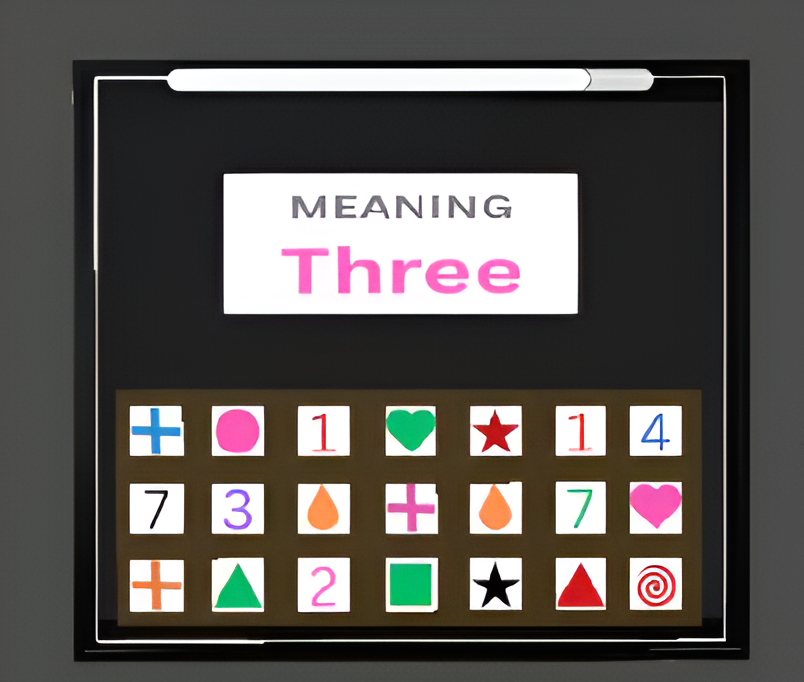}

\caption{Progression of difficulty in the attention task, illustrated by the interfaces at (left) Level 1 and (right) Level 37. Task complexity increases through the addition of choices and the introduction of conflicting stimuli.}

\label{color}
\end{figure*}

The attention task, inspired by ColorCraze from NeuroNation, targets selective attention and processing speed. In each level, participants are presented with a word and must select an item from the available choices based on the specified task condition. In the meaning condition, they select the item that corresponds to the word's semantic meaning. In the color condition, they select the item whose color matches the color of the displayed word.  As the game progresses, the difficulty increases through the addition of more choices and the introduction of conflicting stimuli. The game consists of 41 levels, each with a 4-second time limit. Figure \ref{color} shows the VR interface at Levels 1 and 37.

\subsection{VR System Implementation}
The VR environment was designed to be minimalistic and distraction-free to reduce extraneous cognitive load and isolate intrinsic cognitive load related to the tasks. Participants are placed at the center of a small, enclosed, and empty virtual room with plain walls and no additional objects. A single chair is positioned where the participant sits in the real world. Directly in front of the participant is a virtual screen where the task is displayed with soft lighting. This simple setup minimizes environmental distractions and sensory overload, allowing the participant’s cognitive effort to focus solely on the tasks. Figure \ref{vr} shows the VR environment design.

The experiment was conducted using the HTC VIVE with Tobii Eye Tracking VR Retrofit Service, which provides built-in eye-tracking capabilities essential for capturing gaze behavior. The VR applications were developed in Unity (2020.3.30f1 LTS) using SteamVR (2.14.3), Tobii XR SDK (v3.0.1), and Vive Console for device integration. Development and testing were performed on a Windows 10 Pro 64-bit system equipped with AMD Ryzen 7 3700X CPU, 32 GB RAM, and an NVIDIA GeForce RTX 2080 GPU.

\begin{figure*}[htb]
\centering
\includegraphics[width=10cm, height=8cm]{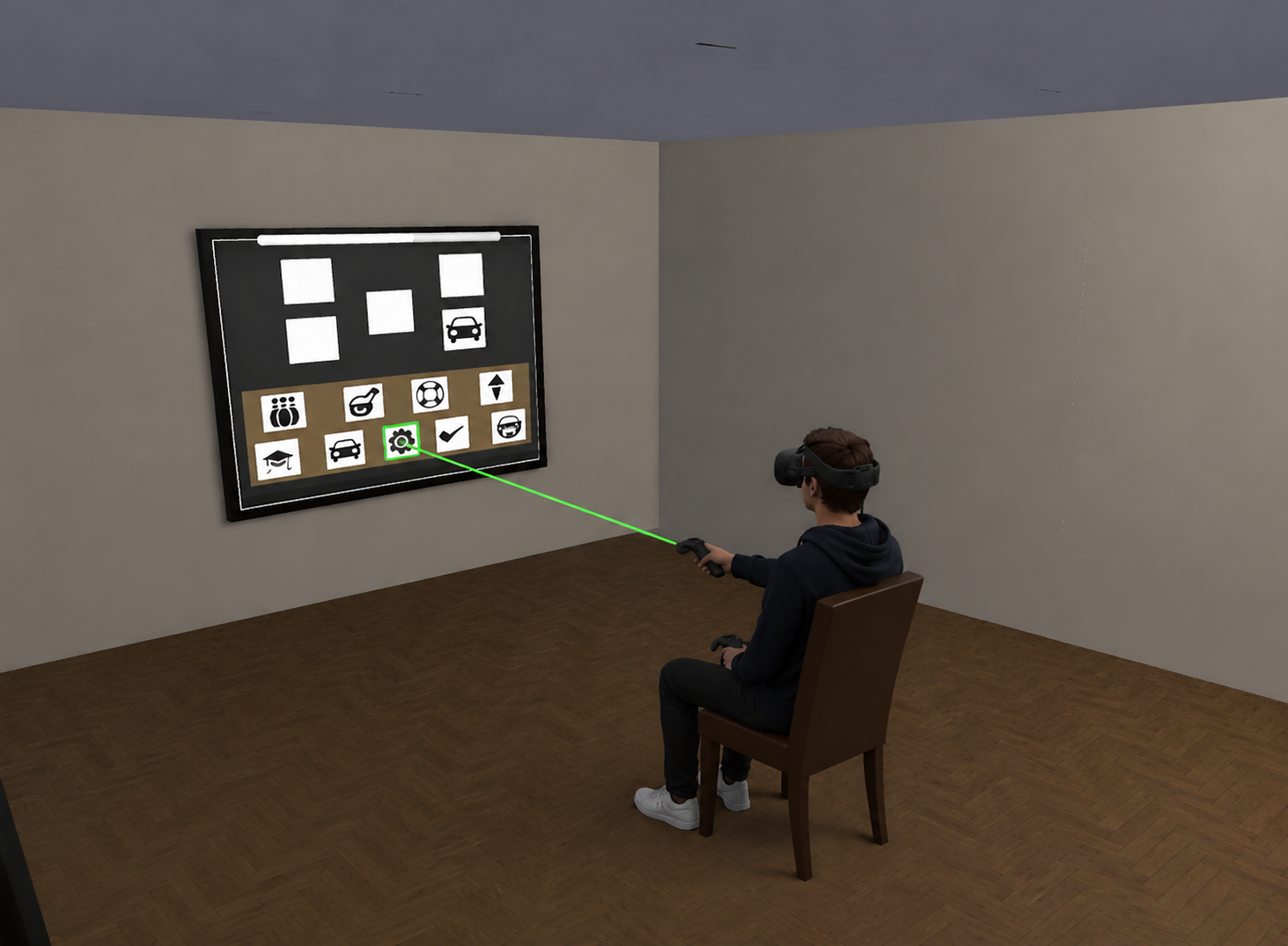}
\caption{A sample image demonstrating the VR setup. The VR environment and task interface correspond to the experimental setup used in the study. A representative participant wearing the headset and holding the VR controller was added for visualization purposes. }
\label{vr}
\end{figure*}

\subsection{Experimental Procedure and Ethical Considerations}
The study recruited 35 participants (14 female and 21 male), aged between 19 and 37, with varying levels of VR experience . Eligibility criteria required participants to be in good health, without neurologicalor visual disorders. None of the participants reported conditions such as color blindness, night blindness, or balance-related issues, ensuring that perceptual or sensory limitations did not interfere with the experimental tasks. The study was reviewed and approved by the Health Sciences Ethics Committee and the Science and Engineering Ethics Committee of Ankara Yildirim Beyazit University.

Participants received instructional videos one day before the experiment, explaining the tasks they would perform during the sessions. On the day of the experiment, they were informed about the purpose of the research, including its goals, procedures, and data usage. Each participant signed an informed consent form and was given the opportunity to ask questions or withdraw at any time without penalty. To assess the risk of simulator sickness, the Virtual Reality Sickness Questionnaire (VRSQ) \cite{vrsq} was administered based on prior VR experience where participants with prior VR experience completed the VRSQ immediately after signing the consent form. Those without VR experience were first given a brief 5-minute VR exposure session, after which they completed the VRSQ to evaluate their tolerance.

\begin{figure*}[htb]
\centering
\includegraphics[width=12cm, height=8cm]{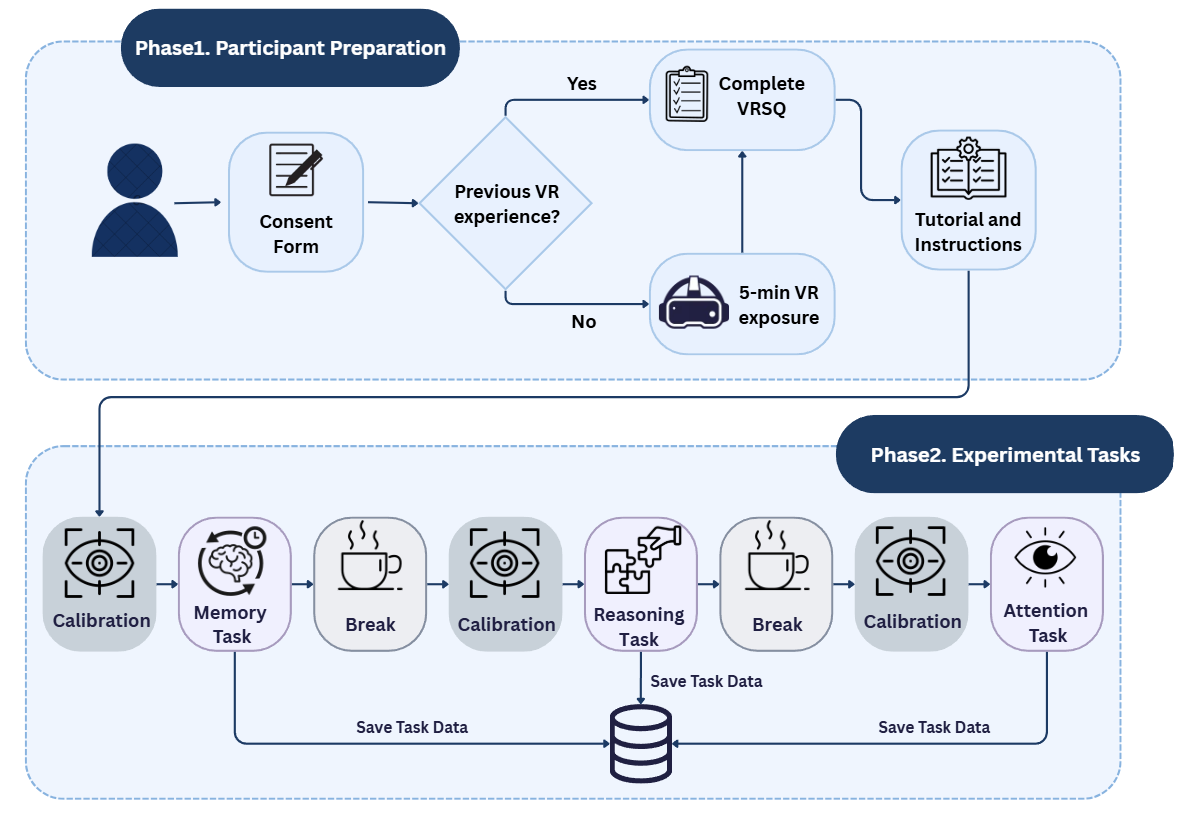}
\caption{Flow diagram of the experimental procedure from participant onboarding to task execution and data collection}
\label{flow}
\end{figure*}

Before each task, they completed a brief tutorial to reinforce the puzzle mechanics. They were also informed about the virtual environment, time constraints, VR equipments, and other task-related instructions. Participants were explicitly instructed to avoid guessing or responding randomly and to perform each task to the best of their ability. They were seated comfortably in a controlled environment to minimize external distractions. Before beginning each task, participants underwent a gaze calibration procedure, which involved properly fitting the headset, adjusting the interpupillary distance (IPD), and completing a five-point calibration. Mental fatigue can arise following cognitively demanding tasks, with effects that may persist even after task completion \cite{fatigue}. To mitigate fatigue and reduce the risk of cognitive overload, participants were given a 15–20-minute break between task sessions. These breaks were intended to maintain participant engagement and promote consistency in data collection across sessions. The overall experimental procedure is illustrated in Figure \ref{flow}.

\subsection{Data Collection and Labeling}

Throughout the task sessions, data were continuously recorded for each level and stored in CSV format. Two main categories of data were collected: \textbf{Eye-Tracking Data} summarized in Table \ref{tab:gaze_data} and \textbf{Task Performance Data} summarized in Table \ref{tab:performance_all}.

\subsubsection{Eye Tracking Data}
Eye-tracking data were collected directly from the VR headset, with additional features derived at runtime. These included the following:

\begin{itemize}
    \item Gaze origin (3D vector)
    \item Gaze direction (3D vector)
    \item Gaze validity (binary)
    \item Blinking status (binary value per eye)
    \item Object name (looked-at object) 

    \item Gaze hit point (3D vector): represents the world-space coordinate \((x, y, z)\) of the intersection point between the gaze ray and the first collidable surface in the virtual environment, computed using raycasting equation \ref{eq1} as follows:

\begin{equation}\label{eq1}
\mathbf{P}_{hit} = \mathbf{O} + t \cdot \mathbf{D},
\end{equation}

where $\mathbf{O}$ is the gaze origin, $\mathbf{D}$ is the normalized gaze direction vector, and $t$ is the distance to the intersection point.

\end{itemize}

\subsubsection{Task Performance Data}

Task performance data capture participant interaction and performance during each level of the experiment. These features include: 
\begin{itemize}
    \item Level Start/End Time
    \item Level Duration
    \item Level Response Correctness 
\end{itemize}

For reasoning and attention tasks, the binary feature \textit{isCorrect} indicates whether the selected answer (\textit{selectedObject}) matches the ground truth. For the memory task, \textit{accuracy} records the correctness of each sequential selection as \textit{yes}, \textit{no}, or \textit{none}, indicating correct, incorrect, or missing responses, respectively. The \textit{selectionTimes} feature records the timestamp of each selection.

\begin{center}
\begin{table*}[!ht]%
\caption{Eye-tracking data recorded during VR experiment for each task \label{tab:gaze_data}}
\begin{tabular*}{\textwidth}{@{\extracolsep\fill}lcc@{\extracolsep\fill}}
\toprule
\textbf{Feature} & \textbf{Description} & \textbf{Unit / Type} \\
\midrule

time &
Timestamp of the recorded sample relative to trial start &
seconds (s) \\

gazeOrigin\_x-y-z &
X, Y, and Z coordinates of the eye position in world space &
meters (m) \\

gazeDirection\_x-y-z &
X, Y, and Z components of the normalized gaze direction vector &
Unit vector \\

gazeIsValid &
Indicates whether gaze ray data is valid and usable &
binary (true/false) \\

isLeftEyeBlinking &
Left eye blinking state at the timestamp &
binary (true/false) \\

isRightEyeBlinking &
Right eye blinking state at the timestamp &
binary (true/false) \\

gaze\_hit\_x-y-z &
X, Y, and Z coordinates of raycast intersection point in world space &
meters (m)\\

object\_name &
Name of the object intersected by gaze ray &
categorical (string) \\

level &
Index of the task level during which the sample was recorded &
integer \\

\bottomrule
\end{tabular*}
\end{table*}
\end{center}

\begin{center}
\begin{table*}[!ht]%
\caption{Task performance features recorded during VR experiment for each task
\label{tab:performance_all}}

\begin{tabular*}{\textwidth}{@{\extracolsep\fill}p{1.5cm}p{6.5cm}p{3cm}p{2cm}@{\extracolsep\fill}}
\toprule
\textbf{Feature} & \textbf{Description} & \textbf{Unit / Type} & \textbf{Task Type} \\
\midrule

level & Index of the task level being performed & integer & All tasks \\

startTime & Timestamp marking the beginning of a level & seconds (s) & All tasks \\

endTime & Timestamp marking the completion of a level & seconds (s) & All tasks \\

duration & Total time taken to complete the level & seconds (s) & All tasks \\

selectedObject & Object chosen by the participant as response  & categorical (string) & Reasoning \& 
Attention \\

isCorrect & Indicates whether the selected object matches the correct answer & binary (true/false) & Reasoning \& Attention \\

accuracy & Correctness per position (yes = correct, no = incorrect, none = unselected) & categorical sequence & Memory \\

selectionTimes & Time taken for each individual selection within a level & sequence (seconds) & Memory \\

\bottomrule
\end{tabular*}
\end{table*}
\end{center}

\subsubsection{Data Labeling}
To ensure that task performance is a valid proxy for intrinsic cognitive load, several potential confounding factors were addressed in the experimental design. \textbf{First}, performance has been widely established as a reliable indicator of cognitive load. Therefore, changes in performance can be interpreted as reflecting variations in cognitive load under controlled conditions \cite{review_eye_contra}. \textbf{Second}, extraneous cognitive load was minimized by controlling factors known to influence it in virtual environments \cite{cl_factors}. This was achieved through a simplified VR environment, consistent and intuitive interactions, standardized instructions, and a familiarization phase. \textbf{Finally}, alternative sources of response variation, including random answering and participant fatigue, were considered. To mitigate these effects, participants were instructed to avoid random responses and were given breaks between tasks to minimize fatigue. These measures helped reduce alternative sources of performance variation, allowing changes in accuracy to serve as a reasonable proxy for intrinsic cognitive load.

Building on this premise, intrinsic cognitive load is inferred through supervised binary labeling based on task performance. Each gaze recording is assigned a \textit{high} or \textit{low} cognitive load label according to the participant’s performance at the corresponding level. For reasoning and attention tasks, labels are derived directly from the \textit{isCorrect} feature, which indicates whether the selected object matches the ground truth. For the memory task, levels are labeled as \textit{low} cognitive load if participants correctly recall at least four objects and \textit{high} cognitive load otherwise, based on the widely accepted notion that average working memory capacity is approximately four items \cite{memory_capacity}.

\subsection{Data Preprocessing}
Eye-tracking data collected in virtual environments are inherently noisy and subject to various sources of variability. To ensure accurate and reliable analysis, a comprehensive preprocessing pipeline was applied prior to feature extraction. This pipeline consisted of subject-level filtering, trial-level filtering, interpolation of missing data, and signal smoothing using a low-pass filter.

\subsubsection{Data Filtering}
\begin{figure*}[htb]
\centering
\includegraphics[width=7cm, height=7cm]{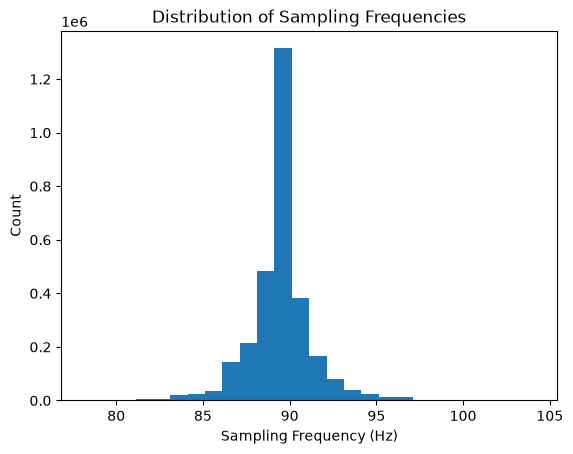}

\caption{Distribution of the observed eye-tracking sampling rates across participants and cognitive tasks.}

\label{fig:sampling_frequency}
\end{figure*}

As an initial step, missing data and sampling irregularities were analyzed. Missing gaze samples may occur due to rapid head movements or temporary tracking loss. Similarly, variations in sampling frequency arise from variations in rendering performance. Since raw eye-tracking data in this study were obtained through a Unity-based application, the sampling frequency depended on the frame rate of the engine, which is influenced by GPU performance and scene complexity resulting in non-uniform sampling frequency \cite{freq_idt}. The distribution of instantaneous sampling frequencies was examined across participants and tasks to assess temporal variability in the recorded gaze data. As shown in Figure \ref{fig:sampling_frequency}, the instantaneous sampling frequency was predominantly concentrated around 90 Hz, with most observations falling between approximately 87 and 92 Hz.

At the participant level, data quality was assessed by computing the proportion of invalid gaze samples. A gaze sample was considered invalid when the \textit{gazeIsValid} feature was false. Participants with an invalid sample ratio exceeding 20\% within a given task were excluded from the analysis of that task.

At the trial level, trial validity was assessed using three criteria: (i) the proportion of invalid gaze samples (missing data) exceeding 20\%; (ii) more than 20\% of the inter-sample intervals exceeding the predefined threshold of 30 ms; and (iii) trial duration falling below the minimum threshold of 1.5 seconds. Trials violating any of these criteria were excluded from subsequent analysis. Additionally, to account for system initialization effects and participant orientation, the first 0.5 seconds of the first trial in each session were removed due to temporal instability and non-task-related behavior.

\subsubsection{Data Interpolation \& Low-Pass Filtering}
In the previous stage, trials containing large temporal gaps or extended invalid gaze segments were excluded to ensure data quality. However, short periods of invalid gaze data are common in eye-tracking recordings and do not necessarily warrant discarding entire trials. To address this, an interpolation strategy was applied to recover short invalid segments while preserving the overall temporal structure of the data. For continuous gaze features, including \textit{gazeOrigin} (x, y, z), \textit{gazeDirection} (x, y, z), and \textit{gazeHit} (x, y, z), linear interpolation was applied to short invalid segments using temporally adjacent valid samples. For the categorical feature \textit{objectName}, missing values were filled using a nearest-neighbor assignment based on temporal proximity to valid observations. To reduce high-frequency noise inherent in eye-tracking signals, a second-order Butterworth low-pass filter was applied to the continuous gaze signals. The cutoff frequency was set to 20 Hz.

\subsection{Feature Extraction}
To analyze participants’ gaze behavior and assess cognitive load during VR-based cognitive tasks, multiple groups of features from raw eye-tracking data were extracted. These included blink features, fixation features, saccade features, and temporal-spatial gaze dynamics.

\subsubsection{Blink Features Extraction}
Blinks were detected using binary eye-state signals indicating whether either the left or right eye was closed at each time step. The blink detection process involved scanning the time series to identify continuous blink segments, recording their start and end timestamps, and computing their durations. A blink segment was considered valid if its duration fell within a predefined physiological range of 50–600 ms. To account for brief interruptions between consecutive blink samples, segments separated by gaps of up to 100 ms were merged into a single blink event. Only valid blink segments were retained for feature extraction, and the following blink-based features were computed per level as shown in Table \ref{tab:features}.

\subsubsection{Fixation Features Extraction}
Fixations were identified using a VR-adapted Dispersion-Threshold Identification (I-DT) algorithm, extended to operate on 3D head-relative gaze vectors rather than 2D screen coordinates \cite{freq_idt}. In this formulation, gaze samples were represented in world space and normalized with respect to the head (gaze origin), enabling robust dispersion estimation in immersive VR environments.

A fixation was defined as a temporally contiguous cluster of gaze samples that satisfied three constraints: (1) spatial dispersion, where all gaze directions within the window remained within a maximum angular deviation of 1.5°; (2) minimum duration, requiring a stable gaze window of at least 200 ms; and (3) sampling consistency, ensuring that all samples within the window were recorded at or above 30 Hz. For each detected fixation, the duration and spatial centroid were computed, and the resulting fixation events were used to extract per-level behavioral features as summarized in Table \ref{tab:features}.

\subsubsection{Saccade Feature Extraction}
Saccades were identified using a modified velocity-threshold identification (I-VT) algorithm based on angular velocity in head-relative 3D gaze space. First, gaze direction vectors were normalized with respect to the participant’s head position, and angular velocity (in degrees/second) was computed between successive samples. A saccade was defined as a sequence of gaze samples satisfying all of the following constraints: (1) angular velocity between 50°/s and 800°/s, (2) duration between 20 ms and 150 ms, and (3) inter-sample temporal gaps not exceeding 30 ms to ensure signal continuity. For each extracted saccade, its amplitude, peak velocity, direction, and speed were computed. These measurements were subsequently aggregated into per-level features, as summarized in Table \ref{tab:features}. 

\subsubsection{Temporal \& Spatial Gaze Features}
Temporal and spatial characteristics of gaze behavior were computed to capture broader patterns of visual exploration and oculomotor variability that may reflect underlying cognitive processing demands during task performance. Specifically, temporal dynamics were captured using angular velocity statistics derived from head-relative gaze direction vectors, reflecting the speed and variability of eye movements over time. In parallel, spatial behavior was characterized through object transition rates, head movement range, and variability in gaze origin and direction, providing insight into how participants navigated the virtual environment. These features were extracted for each level and summarized in Table \ref{tab:features}.

\begin{center}
\begin{table*}[!ht]%
\caption{Summary of extracted eye-tracking features.\label{tab:features}}
\begin{tabular*}{\textwidth}{@{\extracolsep\fill}llll@{\extracolsep\fill}}
\toprule
\textbf{Feature Family} & \textbf{Feature Name} & \textbf{Description} & \textbf{Unit} \\
\midrule

\textbf{Blink} 
& blink\_count 
& Total number of valid blinks in the trial 
& count \\

& blink\_rate 
& Number of blinks per second 
& s$^{-1}$ \\

& mean\_blink\_duration 
& Average duration of valid blinks 
& seconds (s) \\

& total\_blink\_duration 
& Total time spent blinking 
& seconds (s) \\

& longest\_blink\_duration 
& Maximum blink duration 
& seconds (s) \\


& mean\_ibi 
& Mean inter-blink interval 
& seconds (s) \\

\midrule

\textbf{Fixation} 
& num\_fixations 
& Total number of detected fixations 
& count \\

& fixation\_rate 
& Number of fixations per second 
& s$^{-1}$ \\

& avg\_fixation\_duration 
& Mean fixation duration 
& seconds (s) \\

& total\_fixation\_duration 
& Total time spent fixating 
& seconds (s) \\

& proportion\_fixating 
& Fraction of trial spent in fixation 
& ratio \\

& mean\_fixation\_spread\_deg 
& Mean angular dispersion of fixations 
& degrees (°) \\

\midrule

\textbf{Saccade} 
& num\_saccades 
& Total number of detected saccades 
& count \\

& avg\_saccade\_duration 
& Mean saccade duration 
& seconds (s) \\

& total\_saccade\_duration 
& Total time spent in saccades 
& seconds (s) \\

& mean\_amplitude 
& Average angular amplitude of saccades 
& degrees (°) \\

& mean\_peak\_velocity 
& Average peak velocity of saccades 
& deg/s (°s$^{-1}$) \\

& mean\_saccade\_speed 
& Average saccade speed 
& deg/s (°s$^{-1}$) \\

& direction\_entropy 
& Diversity of saccade directions 
& nat \\

& saccade\_rate 
& Number of saccades per second 
& s$^{-1}$ \\

\midrule

\textbf{Temporal \& Spatial} 
& num\_object\_transitions 
& Number of gaze shifts between objects 
& count \\

& object\_transitions\_rate 
& Rate of object transitions 
& s$^{-1}$ \\

& gaze\_origin\_range\_x/y/z 
& Spatial range of head movement 
& meters (m) \\

& std\_gaze\_origin\_x/y/z 
& Variability of head position 
& meters (m) \\

& std\_gaze\_direction\_x/y/z 
& Variability of gaze direction 
& - \\

& angular\_velocity\_mean 
& Mean angular velocity of gaze 
& deg/s (°s$^{-1}$) \\

& angular\_velocity\_std 
& Standard deviation of angular velocity 
& deg/s (°s$^{-1}$) \\

\bottomrule
\end{tabular*}
\end{table*}
\end{center}

\subsection{Feature Selection}
Given the high dimensionality of the extracted gaze features, several feature selection techniques were used to reduce redundancy and enhance model performance. These methods helped identify the most informative features for downstream ML tasks. As a first step, features inherently dependent on trial duration (e.g., total blink time or total fixation duration) were manually filtered out. Since total trial time varied across participants and conditions, retaining such duration-dependent features could have introduced confounding effects. Instead, emphasis was placed on normalized or rate-based metrics.

Feature selection was conducted through a systematic experimental framework, where multiple feature selection strategies were evaluated in combination with different ML models.

The explored feature selection techniques can be categorized as follows:

\begin{itemize}
    \item \textbf{Filter-based methods:} Included correlation-based filtering to eliminate highly correlated features, and univariate statistical methods, namely Mutual Information (MI) and the ANOVA F-test, to rank features according to their relevance to the target variable.

    \item \textbf{Embedded methods:} Elastic Net regularization was used as a model-driven feature selection approach, combining L1 and L2 penalties to shrink the coefficients of less informative features toward zero, thereby promoting a sparse feature representation.

\end{itemize}

\subsection{Machine Learning Models}
\begin{figure*}[htb]
\centering
\includegraphics[width=10cm, height=7cm]{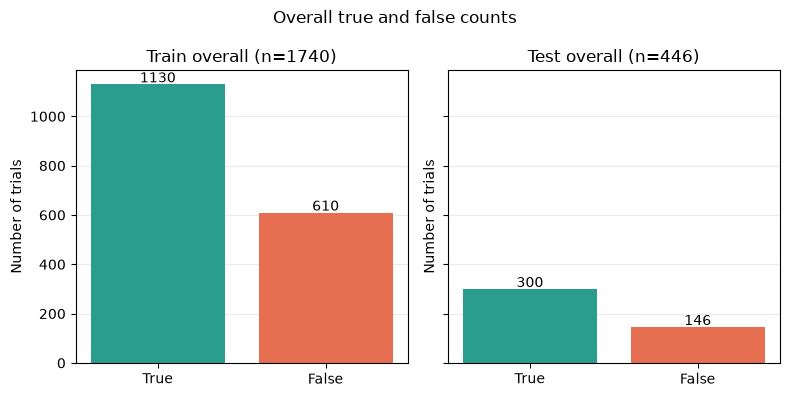}
\caption{Class distribution (True and False) across the training and held-out test sets. True represents low intrinsic cognitive load (correct responses), whereas False represents high intrinsic cognitive load (incorrect responses).}
\label{train_test_split}
\end{figure*}

\begin{figure*}[htb]
\centering
\includegraphics[width=15cm, height=6.5cm]{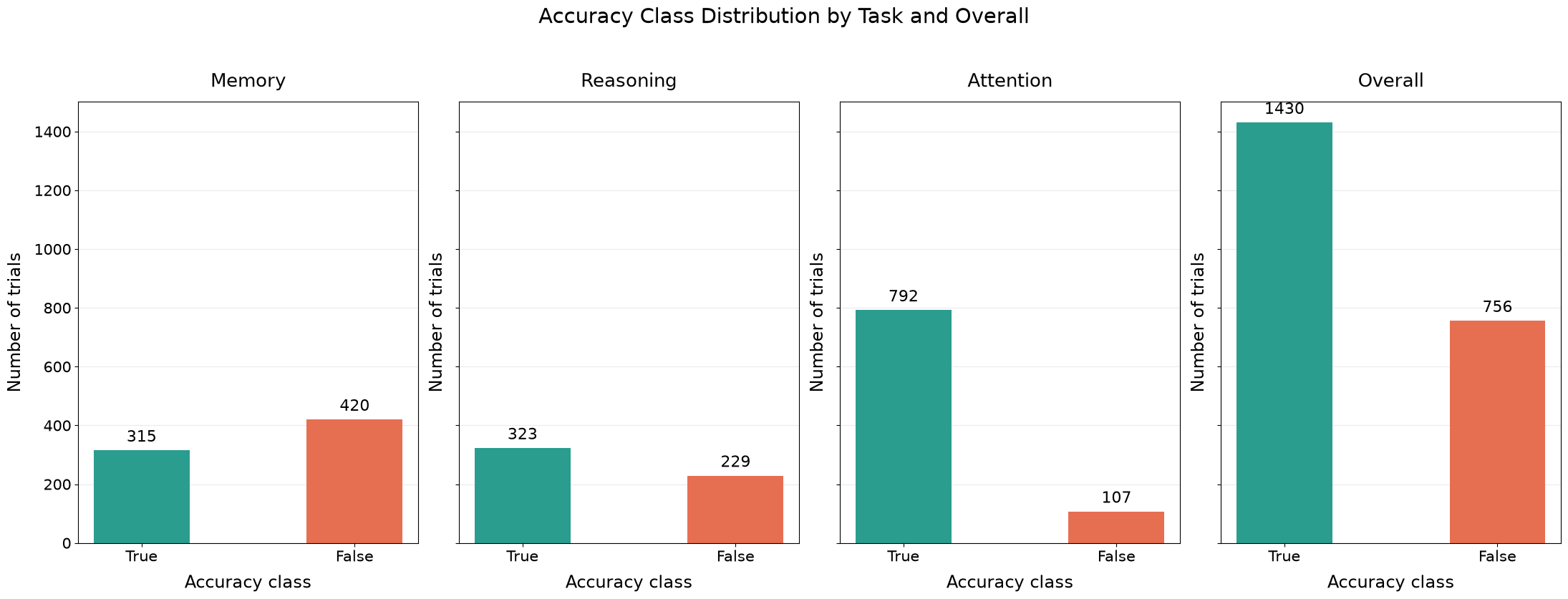}

\caption{Distribution of the two performance-based classes across the attention, memory, and reasoning tasks and the combined dataset. True represents low intrinsic
cognitive load (correct responses), whereas False represents high intrinsic cognitive load (incorrect responses).}

\label{accuracy_lass_dist}
\end{figure*}

To evaluate the effectiveness of the extracted eye-tracking features in predicting cognitive load, multiple ML classifiers were trained and compared. These included Random Forest, Support Vector Machine (SVM), Logistic Regression, k-Nearest Neighbors (kNN), Extreme Gradient Boosting (XGBoost), and Gradient Boosting. The dataset was divided into training and test sets using a participant-level split. Five participants (IDs 5, 9, 14, 26, and 30) were exclusively assigned to the test set, while all observations from the remaining participants were assigned to the training set. This approach enabled the evaluation of model generalization to unseen participants. Hyperparameter optimization was conducted using Optuna with a configured budget of 300 trials and group-aware cross-validation (GroupKFold) where participant IDs used as grouping variables to maintain participant-level separation across training and validation folds. The class distributions across the training and test sets, individual tasks, and the complete dataset are presented in Figures \ref{train_test_split} and \ref{accuracy_lass_dist}. To ensure reproducibility and systematic experiment tracking, all experiments were logged using MLflow.

\subsection{Deep Learning Models}
In addition to feature-based approaches, DL models were applied directly to low-pass-filtered time-series gaze recordings to learn latent representations without manual feature engineering. The input consisted of 11 gaze-related features
representing gaze origin, gaze direction, gaze-hit position, and
left- and right-eye blinking indicators. Models were trained with
a batch size of 4 for a maximum of 150 epochs, using a learning rate
of $10^{-3}$ and weight decay of $10^{-4}$. Early stopping was
configured with a patience of 50 epochs and a minimum improvement
of $10^{-4}$. The classification threshold was set to 0.5. Variable-length sequences were accommodated through batch-level padding. The following architectures were implemented and compared:

\begin{itemize}
    \item \textbf{Transformer:} Comprises an input projection (64 dimensions), sinusoidal positional encoding, two Transformer encoder layers with four attention heads and a feed-forward dimension of 128, masked mean pooling, and dropout (0.2).

    \item \textbf{GRU (Gated Recurrent Unit):} Comprises a single-layer unidirectional GRU (64 hidden units), dropout (0.2), and a fully connected classification layer.

    \item \textbf{CNN-LSTM ( Convolutional Neural Network--Long Short-Term Memory):} Comprises a 1D convolutional layer (32 channels, kernel size 3), batch normalization, ReLU activation, dropout (0.2), a 1-layer unidirectional LSTM (64 hidden units), and a fully connected classification layer.

    \item \textbf{InceptionTime:} Comprises three Inception modules, each with a 16-channel bottleneck, three parallel convolutional branches (32 filters, kernel sizes 9, 19, and 39), and a max-pooling branch (kernel size 3, followed by a 1D convolution). Each module applies batch normalization and ReLU activation. Masked global average pooling, dropout (0.2), and a fully connected classification layer follow.

\end{itemize}

\section{Results}\label{sec3}
\subsection{Eye Behavior Patterns Across Tasks and Difficulty Levels}
\begin{figure*}[htb]
\centering
\includegraphics[width=15cm, height=5cm]{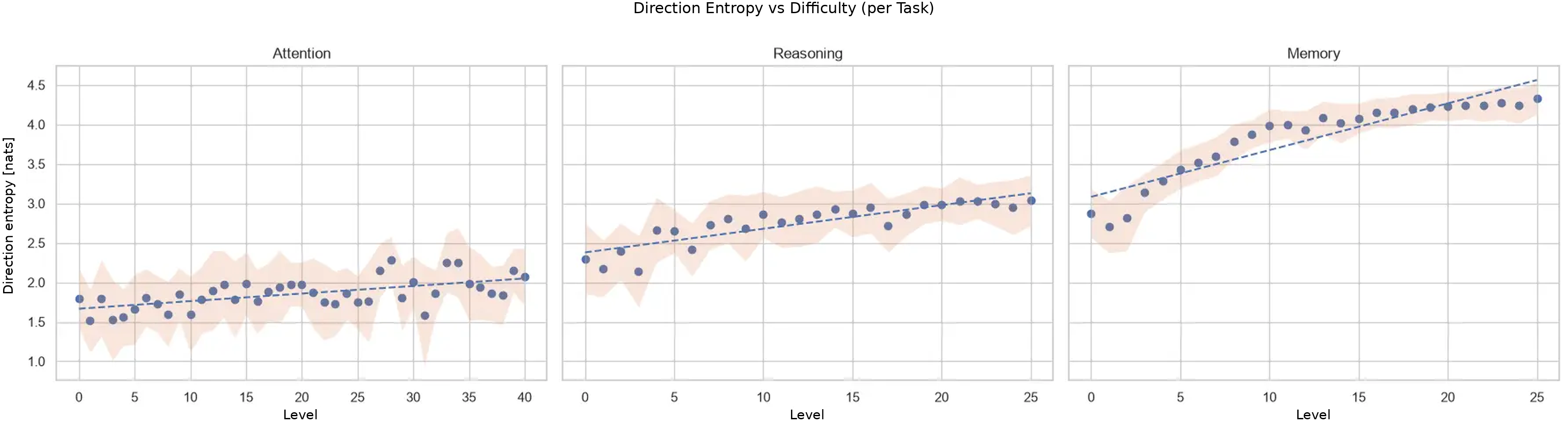}

\caption{Mean direction entropy across task levels for the attention, reasoning, and memory tasks.}
\label{direction_entropy}
\end{figure*}

\begin{figure*}[htb]
\centering
\includegraphics[width=15cm, height=5cm]{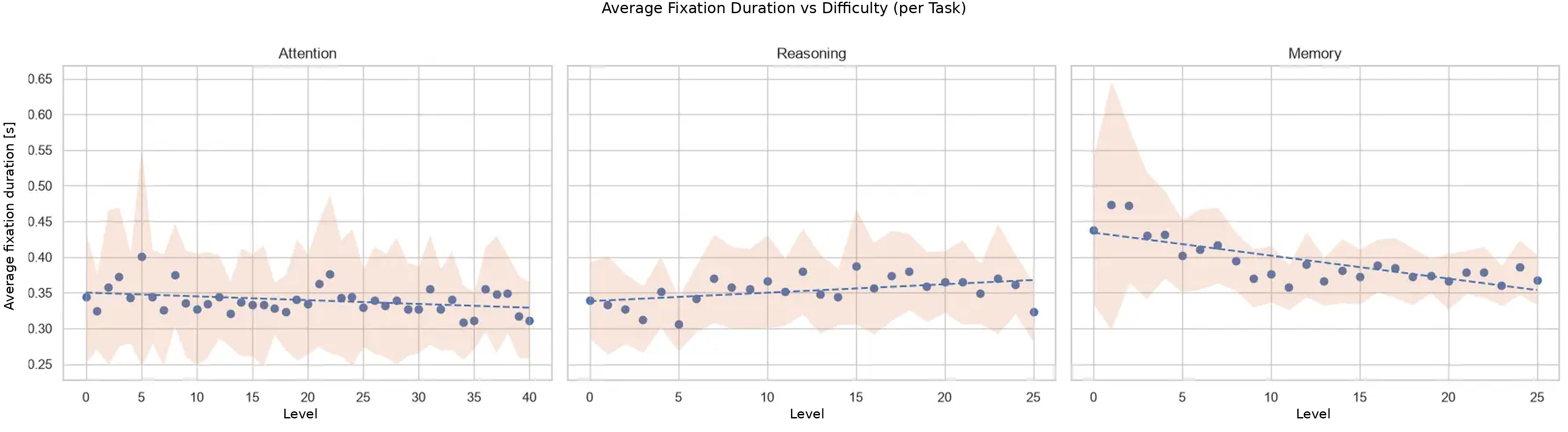}
\caption{Mean fixation duration across task levels for the attention, reasoning, and memory tasks, showing task-dependent patterns in fixation behavior as difficulty increases.}

\label{fixation_mean_duration}
\end{figure*}

\begin{figure*}[htb]
\centering
\includegraphics[width=15cm, height=5cm]{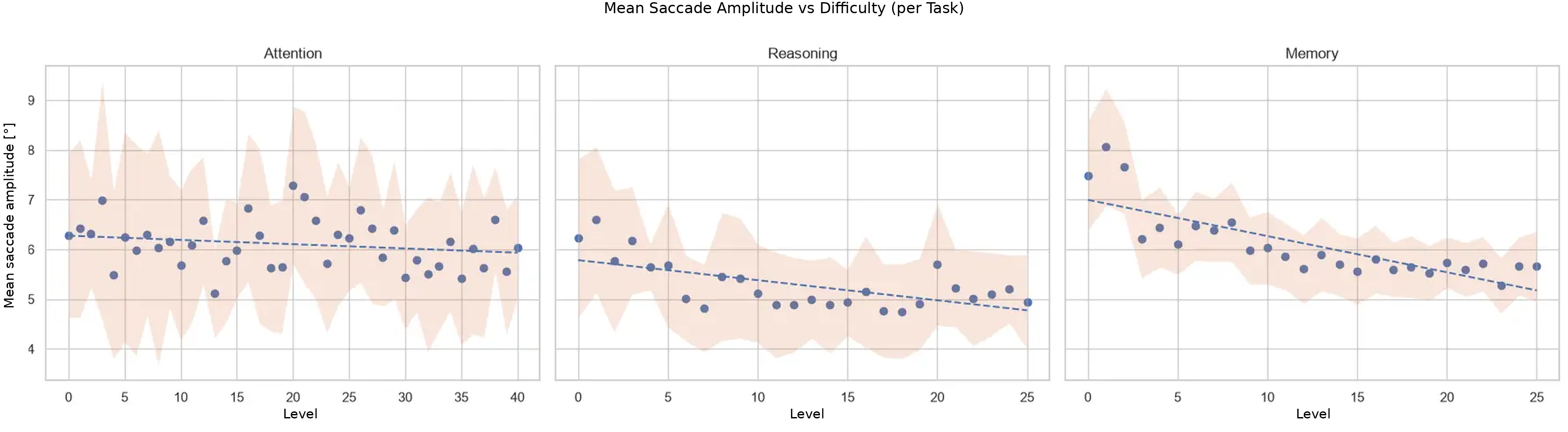}
\caption{Mean saccade amplitude remained comparatively stable in the attention task
but generally decreased with increasing task level in the reasoning and memory tasks. }
\label{amplitude_mean}
\end{figure*}

\begin{figure*}[htb]
\centering
\includegraphics[width=15cm, height=5cm]{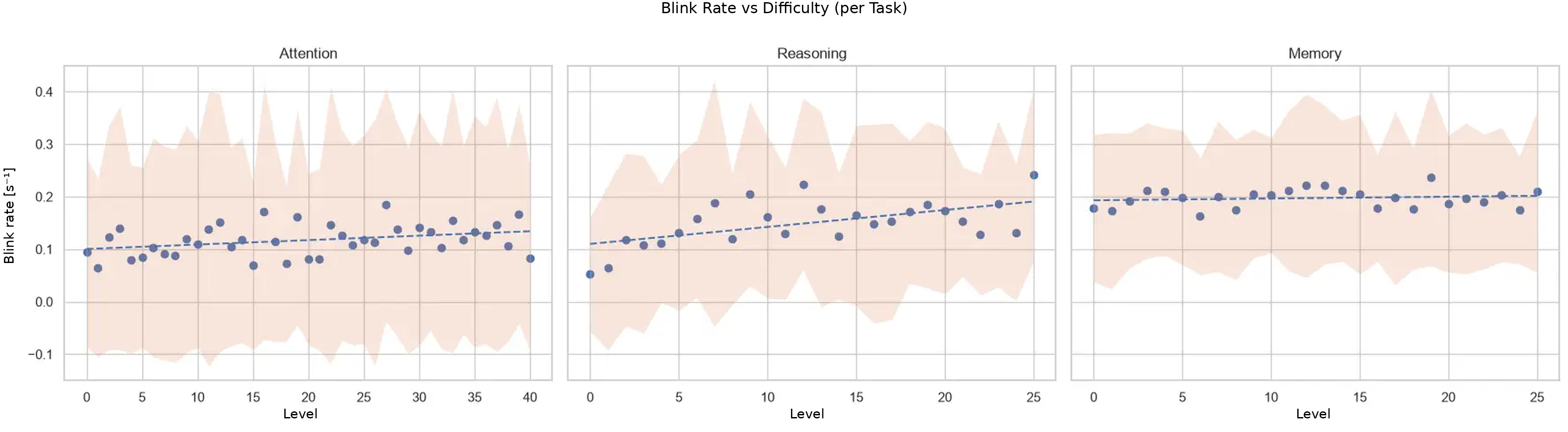}
\caption{Blink rate exhibited relatively stable mean values with considerable variability across all three tasks.}
\label{blink_rate}
\end{figure*}

Eye-tracking features exhibited task-dependent patterns across the attention, reasoning, and memory tasks. As shown in Figure \ref{direction_entropy}, direction entropy increased across task levels in all three tasks, with the most pronounced increase observed in the memory task. This suggests that gaze-direction variability increased as task difficulty progressed. Mean fixation duration (Figure \ref{fixation_mean_duration}) followed different patterns across tasks: it remained relatively stable in the attention task, increased modestly in the reasoning task, and decreased in the memory task. Similarly, mean saccade amplitude (Figure \ref{amplitude_mean}) remained comparatively stable in the attention task but generally decreased with increasing task level in the reasoning and memory tasks, with a more pronounced decline in the latter. Blink-related features generally displayed weaker or less consistent trends across difficulty levels as shown in Figure \ref{blink_rate}. Overall, these findings indicate that eye-movement patterns varied across tasks and their progression, rather than following a uniform trend across all conditions.

\subsection{Overall Predictive Performance}

Table \ref{tab:ml_model_results} presents the performance of the evaluated ML models with different feature-selection methods on the held-out test set. Among the evaluated configurations, \textbf{Random Forest} with Correlation + ANOVA feature selection achieved the best overall performance, obtaining an accuracy of \textbf{82.29\%}, Macro-F1 of \textbf{80.56\%}, and ROC-AUC of \textbf{0.860}. It also demonstrated relatively balanced performance across the two classes, with False Recall and True Recall of \textbf{80.14\%} and \textbf{83.33\%}, respectively. The other ML configurations achieved accuracies ranging from \textbf{75.11\%} to \textbf{79.82\%}, with Macro-F1 scores between \textbf{73.69\%} and \textbf{78.19\%}.

For DL models trained on raw gaze sequences, Table \ref{tab:dl_model_results} shows that the \textbf{Transformer} achieved the best overall performance, with an accuracy of \textbf{84.53\%}, Macro-F1 of \textbf{82.34\%}, and ROC-AUC of \textbf{0.8773}. However, its performance was unbalanced across the two classes, with a higher True Recall (\textbf{89.00\%}) than False Recall (\textbf{75.34\%}), indicating better recognition of low cognitive-load instances than high cognitive-load instances.

InceptionTime and GRU demonstrated similar overall performance, achieving Macro-F1 scores of \textbf{76.91\%} and \textbf{76.82\%}, respectively. While CNN-LSTM achieved the lowest overall performance, with a Macro-F1 score of \textbf{71.67\%}.

\begin{figure*}[htb]
\centering
\includegraphics[width=7cm, height=7cm]{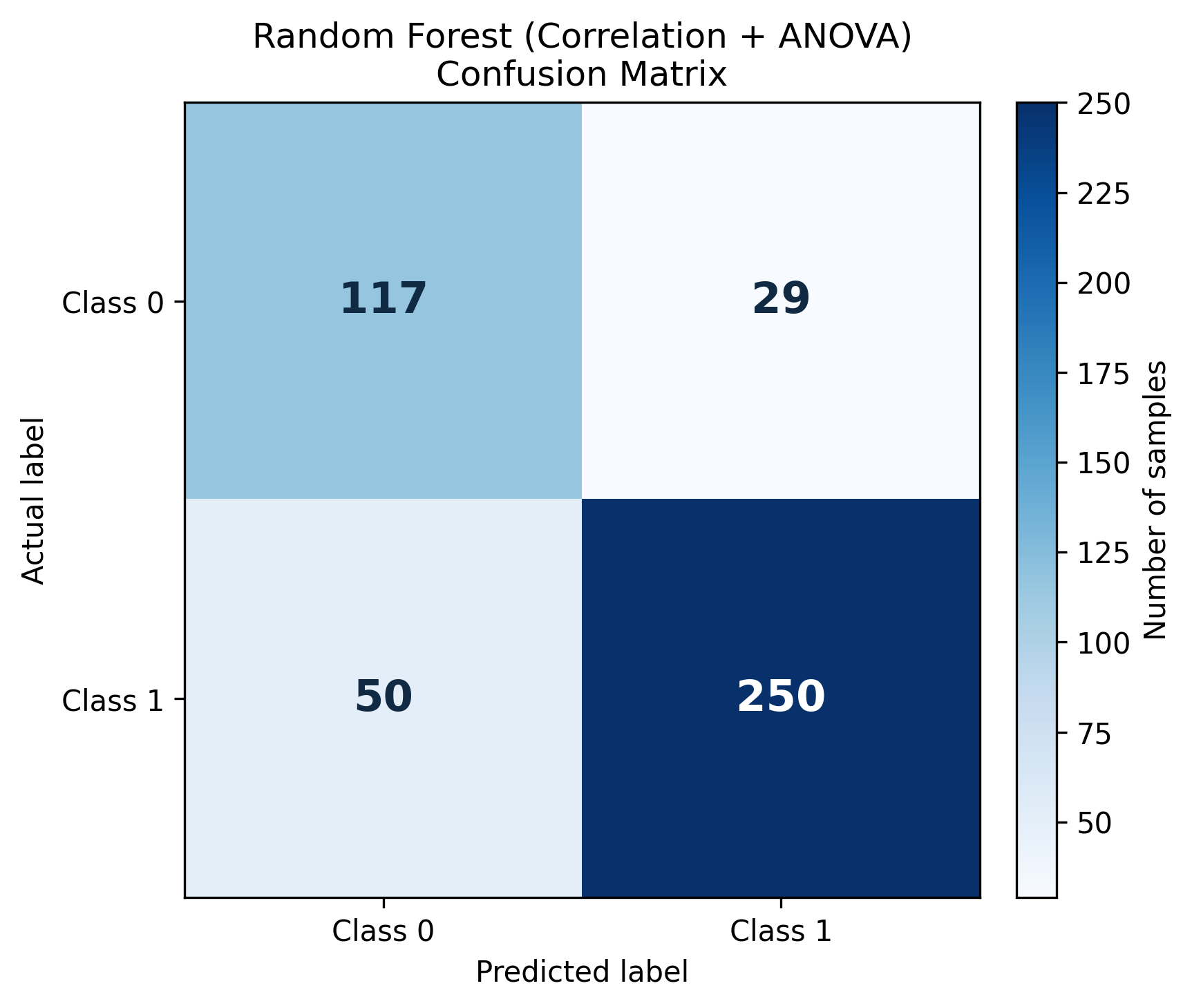}
\hspace{0.5cm} 
\includegraphics[width=7cm , height=7cm]{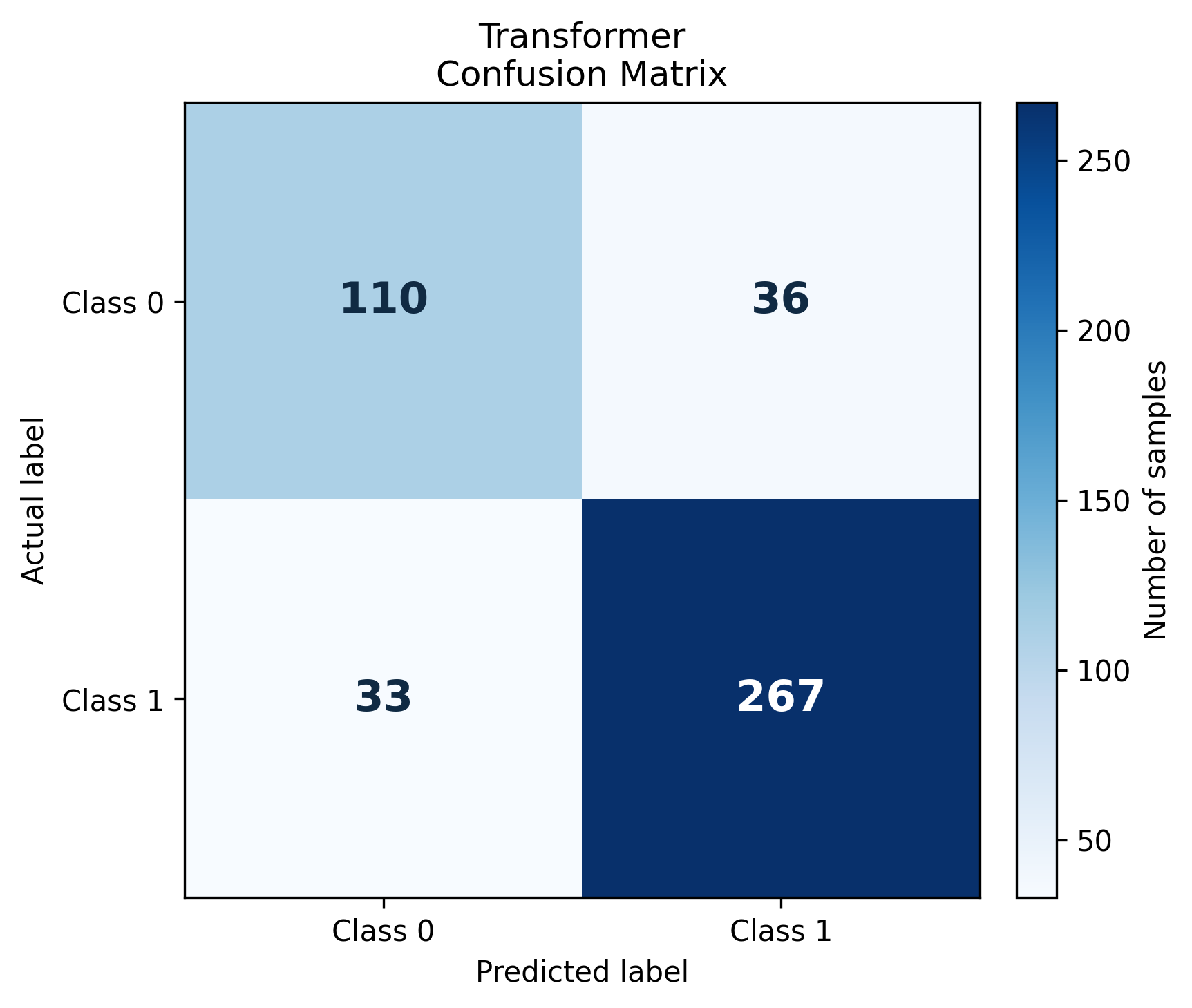}
\caption{Confusion matrices of the best-performing machine learning and deep learning models on the held-out test set: (left) Random Forest with Correlation + ANOVA feature selection and (right) Transformer.}

\label{con_mat}
\end{figure*}

Comparing the best-performing models from both approaches, the Transformer outperformed Random Forest with Correlation + ANOVA across the principal overall performance metrics, achieving a higher Macro-F1 score (82.34\% vs. 80.56\%). However, Random Forest demonstrated more balanced performance across the two classes, with a smaller difference between True Recall and False Recall (83.33\% vs. 80.14\%), compared with the Transformer (89.00\% vs. 75.34\%). This suggests that although the Transformer achieved better overall performance, Random Forest provided more consistent recognition of both low- and high-cognitive-load instances. Overall, both feature-based learning using Random Forest and DL using the Transformer on raw gaze sequences show promise for cognitive-load classification. Figure \ref{con_mat} presents the confusion matrices of the best-performing ML (Random Forest) and DL (Transformer) models.

\begin{center}
\begin{table*}[!ht]
\centering
\caption{Performance of machine learning models with selected feature-selection methods on the held-out test set.}
\label{tab:ml_model_results}
\begin{tabular*}{\textwidth}{@{\extracolsep\fill}p{3cm}p{3cm}p{1.5cm}p{1.5cm}p{2cm}p{2cm}p{1.5cm}@{\extracolsep\fill}}
\toprule
\textbf{Model} &
\textbf{Feature Selection} &
\textbf{Accuracy (\%)} &
\textbf{Macro-F1 (\%)} &
\textbf{False Recall (\%)} &
\textbf{True Recall (\%)} &
\textbf{ROC-AUC} \\
\midrule

Random Forest & Corr + ANOVA & \textbf{82.29} & \textbf{80.56} & \textbf{80.14} & \textbf{83.33} & \textbf{0.860} \\
Random Forest & Elastic Net & 79.82 & 78.13 & 79.45 & 80.00 & 0.857 \\
Random Forest & Corr + MI & 79.60 & 77.26 & 72.60 & 83.00 & 0.853 \\

\midrule
Logistic Regression & Elastic Net & 79.82 & 78.19 & 80.14 & 79.67 & 0.797 \\
Logistic Regression & Corr + MI & 78.48 & 76.41 & 74.66 & 80.33 & 0.841 \\
Logistic Regression & Corr + ANOVA & 78.03 & 75.70 & 71.92 & 81.00 & 0.821 \\

\midrule
SVM & Corr + MI & 79.15 & 77.18 & 76.03 & 80.67 & 0.841 \\
SVM & Elastic Net & 77.13 & 74.63 & 69.86 & 80.67 & 0.820 \\
SVM & Corr + ANOVA & 75.56 & 73.69 & 74.66 & 76.00 & 0.821 \\

\midrule
XGB & Elastic Net & 78.70 & 76.26 & 71.23 & 82.33 & 0.853 \\
XGB & Corr + MI & 78.70 & 76.48 & 73.29 & 81.33 & 0.848 \\
XGB & Corr + ANOVA & 78.03 & 76.05 & 75.34 & 79.33 & 0.848 \\

\midrule
Gradient Boosting & Corr + MI & 78.03 & 76.37 & 78.77 & 77.67 & 0.846 \\
Gradient Boosting & Corr + ANOVA & 77.35 & 75.42 & 75.34 & 78.33 & 0.841 \\

\midrule
kNN & Corr + MI & 78.25 & 76.13 & 73.97 & 80.33 & 0.808 \\
kNN & Corr + ANOVA & 75.11 & 73.77 & 80.14 & 72.67 & 0.807 \\

\bottomrule
\end{tabular*}
\end{table*}
\end{center}

\begin{center}
\begin{table*}[!ht]
\centering
\caption{Performance of deep learning models on the held-out test set.}
\label{tab:dl_model_results}
\begin{tabular*}{\textwidth}{@{\extracolsep{\fill}}lccccc@{}}
\toprule
\textbf{Model} &
\textbf{Accuracy (\%)} &
\textbf{Macro-F1 (\%)} &
\textbf{False Recall (\%)} &
\textbf{True Recall (\%)} &
\textbf{ROC-AUC} \\
\midrule
Transformer    & \textbf{84.53} & \textbf{82.34} & \textbf{75.34} & \textbf{89.00} & \textbf{0.8773} \\
InceptionTime  & 78.48 & 76.91 & 80.14 & 77.67 & 0.8667 \\
GRU            & 78.25 & 76.82 & 81.51 & 76.67 & 0.8643 \\
CNN-LSTM       & 75.78 & 71.67 & 57.53 & 84.67 & 0.7842 \\
\bottomrule
\end{tabular*}
\end{table*}
\end{center}

\subsection{Generalization Across Participants}   

\begin{figure*}[htb]
\centering
\includegraphics[width=12cm, height=7 cm]{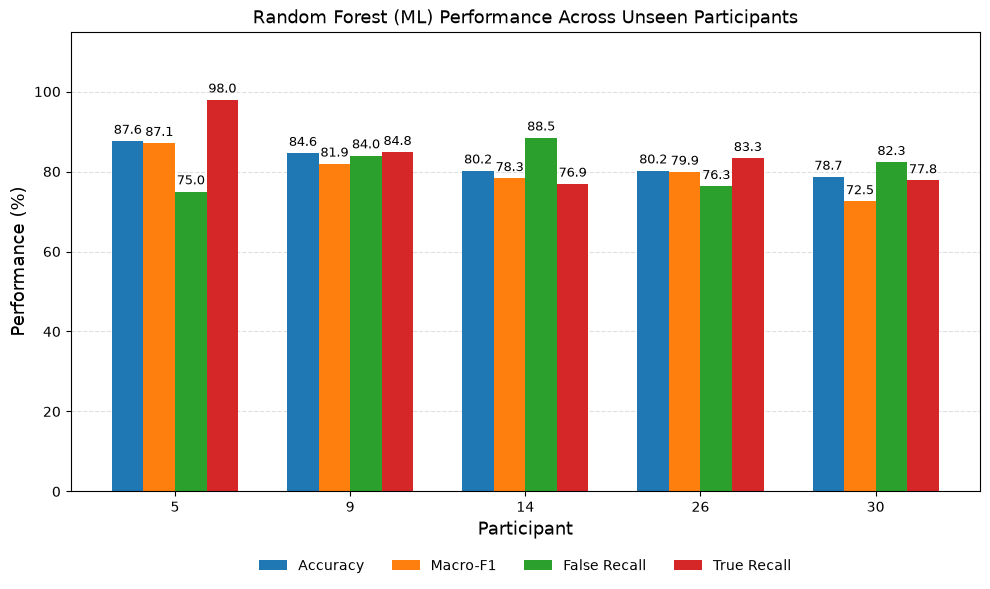}
\caption{Random Forest performance across the five held-out test participants. The plot shows accuracy, Macro-F1, False Recall, and True Recall for each participant.}
\label{ml_per_participant}
\end{figure*}

\begin{figure*}[htb]
\centering
\includegraphics[width=12cm, height=7cm]{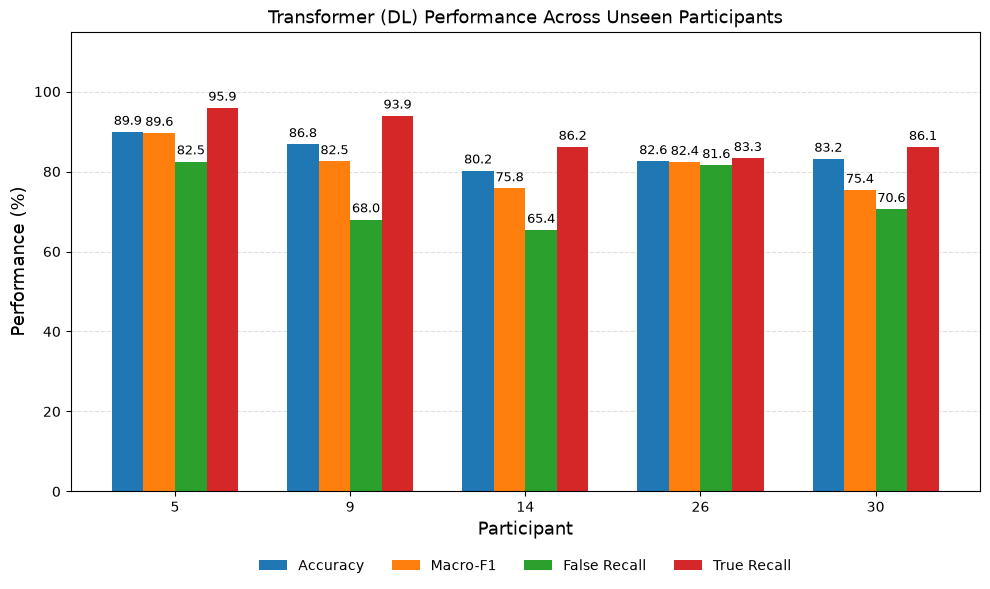}
\caption{Transformer model performance across the five held-out test participants. The plot shows accuracy, Macro-F1, False Recall, and True Recall for each participant.}
\label{dl_per_participant}
\end{figure*}

To evaluate generalization to unseen participants, the best-performing ML and DL models were evaluated on five held-out participants. Random Forest achieved a mean accuracy of 82.27 ± 3.43\% and a Macro-F1 of 79.96 ± 5.48\%, with relatively balanced False Recall (81.23 ± 5.19\%) and True Recall (84.17 ± 7.90\%). The Transformer achieved higher mean accuracy (84.53 ± 4.07\%) and Macro-F1 (81.14 ± 5.67\%), but showed a greater difference between False Recall (73.61 ± 7.42\%) and True Recall (89.09 ± 5.39\%). Overall, both models demonstrated generalization to unseen participants, with the Transformer achieving better overall performance and Random Forest exhibiting more balanced recognition across the two classes. These findings are consistent with the overall test results presented earlier. Figures \ref{ml_per_participant} and \ref{dl_per_participant} illustrate the performance of the Random Forest and Transformer models, respectively, across the five held-out participants. Table \ref{tab:model_participant_results} summarizes the mean and standard deviation of their performance metrics.

\subsection{Performance Across Tasks}
\begin{figure*}[htb]
\centering
\includegraphics[width=12cm, height=7 cm]{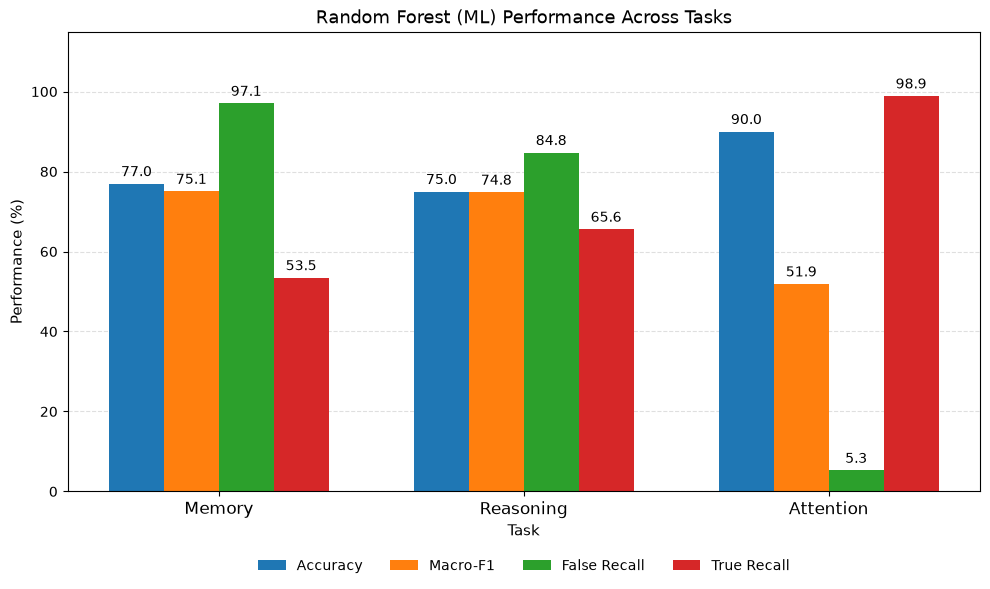}

\caption{Performance of the Random Forest model across the attention, memory, and reasoning tasks, evaluated using accuracy, Macro-F1, False Recall, and True Recall.}

\label{ml_per_task}
\end{figure*}

\begin{figure*}[htb]
\centering
\includegraphics[width=12cm, height=7cm]{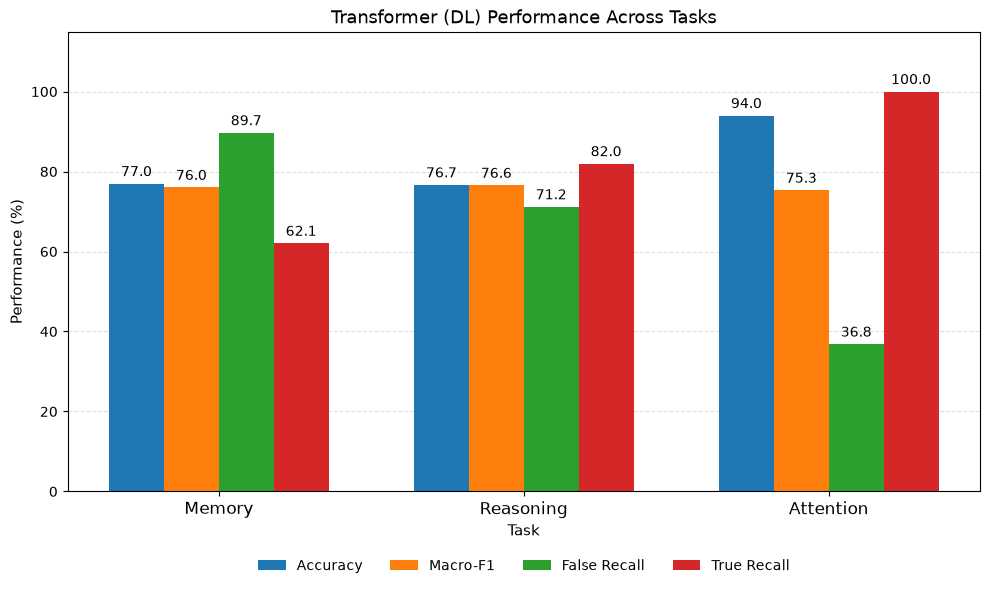}

\caption{Performance of the Transformer model across the attention, memory, and reasoning tasks, evaluated using accuracy, Macro-F1, False Recall, and True Recall.}

\label{dl_per_task}
\end{figure*}

To examine the best models' ability to capture cognitive-load-related patterns across different types of cognitive tasks, their performance was evaluated separately on the Memory, Reasoning, and Attention tasks. Figure \ref{ml_per_task} and Figure \ref{dl_per_task} illustrate the performance of Random Forest and Transformer across the three tasks, respectively. A notable similarity between the two models is their performance across the three cognitive tasks. Both models performed relatively well on the Memory and Reasoning tasks, achieving comparable accuracy values ranging from 75\% to 77\% for Random Forest and from 76.7\% to 77\% for the Transformer. However, their performance differed considerably on the Attention task. Although both models achieved high accuracy, reaching 90\% for Random Forest and 94\% for the Transformer, their False Recall dropped substantially to 5.26\% and 36.84\%, respectively. In contrast, True Recall reached 98.90\% for Random Forest and 100\% for the Transformer. This pattern suggests that both models struggled to identify high-cognitive-load instances in the Attention task. This difference may be attributed to the pronounced class imbalance in the Attention task, as illustrated in Figure \ref{accuracy_lass_dist}. Of the \textbf{899} instances, \textbf{792 (88.10\%)} belonged to the true class (low cognitive load), whereas only \textbf{107 (11.90\%)} belonged to the false class (high cognitive load). Such an imbalance may bias the models towards predicting the majority class. Another possible contributing factor is the short duration of each Attention trial, which was limited to a maximum of four seconds. This may have restricted the amount of eye-tracking data available limiting the models' ability to capture informative gaze patterns associated with high cognitive load. Table \ref{tab:task_generalization_results} summarizes the mean and standard deviation of the performance metrics for both models across the three VR tasks.

\begin{center}
\begin{table*}[!ht]
\centering
\caption{Mean and standard deviation of model performance across the five held-out test participants.}
\label{tab:model_participant_results}
\begin{tabular*}{\textwidth}{@{\extracolsep{\fill}}lcccc@{}}
\toprule
\textbf{Model} &
\textbf{Accuracy (\%)} &
\textbf{Macro-F1 (\%)} &
\textbf{False Recall (\%)} &
\textbf{True Recall (\%)} \\
\midrule
Random Forest & $82.27 \pm 3.43$ & $79.96 \pm 5.48$ & $81.23 \pm 5.19$ & $84.17 \pm 7.90$ \\
Transformer   & $84.53 \pm 4.07$ & $81.14 \pm 5.67$ & $73.61 \pm 7.42$ & $89.09 \pm 5.39$ \\
\bottomrule
\end{tabular*}
\end{table*}
\end{center}

\begin{table*}[!ht]
\centering
\caption{Mean and standard deviation of model performance across the three VR tasks.}
\label{tab:task_generalization_results}
\begin{tabular*}{\textwidth}{@{\extracolsep{\fill}}lcccc@{}}
\toprule
\textbf{Model} &
\textbf{Accuracy (\%)} &
\textbf{Macro-F1 (\%)} &
\textbf{False Recall (\%)} &
\textbf{True Recall (\%)} \\
\midrule
Random Forest & $80.66 \pm 8.15$ & $67.26 \pm 13.30$ & $62.36 \pm 49.83$ & $72.64 \pm 23.53$ \\
Transformer   & $82.55 \pm 9.92$ & $75.97 \pm 0.62$  & $65.91 \pm 26.82$ & $81.35 \pm 18.97$ \\
\bottomrule
\end{tabular*}
\end{table*}

\section{Conclusion}\label{sec3}

This study presented a non-intrusive, eye-tracking-based framework for assessing intrinsic cognitive load in immersive VR. The proposed approach leverages eye-tracking signals integrated into modern VR headsets to provide an objective and practical means of monitoring cognitive demands without requiring additional physiological sensors. Unlike approaches that treat cognitive load as a single construct, this study focuses specifically on intrinsic cognitive load by systematically manipulating task difficulty while minimizing extraneous cognitive demands. To achieve this, three VR tasks targeting distinct cognitive functions, namely memory, reasoning, and attention, were developed. Task difficulty was progressively increased across levels, and task performance was used as an objective proxy for intrinsic cognitive load, with incorrect responses indicating higher cognitive demands and correct responses indicating lower demands.

Eye-tracking data and task-performance measures were collected from 35 participants across the three tasks. The analysis revealed task-dependent variations in eye-movement patterns, demonstrating that gaze behavior does not follow a uniform trend across different cognitive activities. Furthermore, changes in several eye-tracking features were observed as task difficulty increased, highlighting the influence of both cognitive demands and task characteristics on gaze behavior. These findings emphasize the importance of considering different cognitive functions when investigating the relationship between eye movements and cognitive load.

To investigate the predictive potential of eye-tracking data, both conventional machine learning and deep learning approaches were evaluated. Among the machine learning models, Random Forest using Correlation + ANOVA feature selection achieved the best performance, with a test accuracy of 82.29\%, a Macro-F1 score of 80.56\%, and a ROC-AUC of 0.860. Among the deep learning models, the Transformer achieved the highest performance, reaching a test accuracy of 84.53\%, a Macro-F1 score of 82.34\%, and a ROC-AUC of 0.8773. These results demonstrate the potential of both approaches to infer cognitive load from eye-tracking behavior, supporting the usefulness of both engineered features and learned sequential representations for cognitive load assessment.

The evaluation on five held-out participants further demonstrated that both models could generalize to individuals not represented in the training data. The Transformer achieved higher average accuracy and Macro-F1 across these participants, whereas Random Forest showed more balanced recognition of the two classes. Nevertheless, performance varied across tasks, particularly in the recognition of high cognitive load instances. This limitation was especially evident in the Attention task, where pronounced class imbalance and the short duration of individual trials may have contributed to reduced False Recall.

In addition to the proposed assessment approach, this study contributes a complete, end-to-end framework encompassing the VR task implementations, data collection, preprocessing, feature extraction, and model evaluation. The framework and collected dataset are made publicly available to support reproducibility and facilitate further research in eye-tracking-based cognitive load assessment.

\section{Limitations and Future Work}
Despite the promising results, this study has several limitations that should be addressed in future research. First, the experimental tasks were specifically designed for this study and performed in a controlled VR environment in which participants remained stationary. Although this setup helped minimize additional cognitive demands and maintain consistent experimental conditions, it does not fully represent more dynamic VR experiences involving physical movement and interaction with complex environments. Consequently, the generalizability of the findings to such scenarios remains uncertain. Future studies should investigate eye-tracking-based cognitive load assessment in more diverse and interactive VR environments.

Second, the study was conducted with a relatively small sample of 35 participants, and the eye-tracking data were collected at a sampling frequency of approximately 90 Hz. These constraints may limit the diversity of the collected data and the temporal resolution available for capturing rapid eye movements. Future research should consider larger and more diverse participant populations, as well as higher-frequency eye-tracking systems where available, to improve the robustness of the findings and investigate finer-grained eye-movement characteristics.

Another important consideration is the privacy implications of collecting and processing eye-tracking data. Real-time eye movements may reveal sensitive information about users' identity. Therefore, the use of eye tracking in practical VR applications raises concerns regarding data security, informed consent, storage, and potential misuse. Future implementations should incorporate privacy-preserving data collection and processing practices, transparent consent procedures, and appropriate safeguards to ensure that users retain control over their personal data.

Furthermore, the present study formulated cognitive load assessment as a binary classification problem, distinguishing between low and high intrinsic cognitive load based on task performance. While this formulation provides a straightforward approach to investigating the relationship between eye movements and task difficulty, it may oversimplify the continuous and multidimensional nature of cognitive load. Future work could investigate multi-class classification to represent different levels of cognitive load or explore regression-based approaches that estimate cognitive load along a continuous scale. 

Addressing these limitations would help establish more reliable and generalizable approaches to eye-tracking-based cognitive load assessment and support their application in real-world immersive VR environments.

\bibliographystyle{unsrt}  


\bibliography{references}

\end{document}